\documentclass[10pt]{article}

\usepackage[utf8]{inputenc}
\usepackage[T1]{fontenc}
\usepackage[margin=1in]{geometry}
\usepackage{amsmath,amssymb,mathtools}
\usepackage{graphicx}
\usepackage{booktabs}
\usepackage{multirow}
\usepackage{array}
\usepackage{microtype}
\usepackage{xcolor}
\usepackage{enumitem}
\usepackage[font=small,labelfont=bf]{caption}
\usepackage{subcaption}
\usepackage[colorlinks=true,linkcolor=red!60!black,citecolor=green!45!black,urlcolor=cyan!50!black]{hyperref}
\usepackage[numbers,sort&compress]{natbib}
\usepackage{tcolorbox}
\usepackage{tikz}
\usetikzlibrary{positioning,arrows.meta,fit,calc,shapes.geometric}

\graphicspath{{figures/}}

\newcommand{\titlerule}{\noindent\rule{\textwidth}{1.2pt}}

\newcommand{\Thw}{\ensuremath{T_{\mathrm{HW}}}}
\newcommand{\Tbase}{\ensuremath{T_{\mathrm{baseline}}}}
\newcommand{\Tcand}{\ensuremath{T_{\mathrm{cand}}}}
\newcommand{\wc}{\ensuremath{w_c}}\newcommand{\wf}{\ensuremath{w_f}}
\renewcommand{\wp}{\ensuremath{w_p}}\newcommand{\wb}{\ensuremath{w_b}}

\title{\bfseries\scshape CANN Bench 2: Evolving a Hardware-Anchored\\
Kernel Benchmark to the Frontier}
\author{%
  \normalsize Jiasheng Li\textsuperscript{1}, Xue-Jian Gao\textsuperscript{1,*},
  Deng Pan\textsuperscript{1}, Junyi Fan\textsuperscript{1},
  Xinxian Chen\textsuperscript{1} \\
  \normalsize Yueming Su\textsuperscript{1}, Dongxu Wang\textsuperscript{1},
  Yiming Jiao\textsuperscript{1}, Zhi Yan\textsuperscript{1},
  Jiawei Liu\textsuperscript{2} \\
  \normalsize Zhenyu Chen\textsuperscript{2}, Lingchao Zheng\textsuperscript{1},
  Jun Li\textsuperscript{1},
  Yuwei Fan\textsuperscript{1,}\thanks{Corresponding authors: Yuwei Fan
    (\href{mailto:fanyuwei2@huawei.com}{\texttt{fanyuwei2@huawei.com}}) and
    Xue-Jian Gao
    (\href{mailto:gao.xuejian@huawei.com}{\texttt{gao.xuejian@huawei.com}}).} \\[4pt]
  \small \textsuperscript{1}Huawei \\
  \small \textsuperscript{2}State Key Laboratory for Novel Software Technology,
  Nanjing University, China%
}
\date{}

\begin{document}
\titlerule\vspace{2pt}
{\let\newpage\relax\maketitle}
\vspace{-18pt}\titlerule

\begin{abstract}
% Abstract — input inside the abstract environment of main.tex
CANN Bench~2 is the second season of CANN Bench, the open benchmark for
AI-generated operator kernels on Ascend NPUs. The first season received more
than 18{,}000 submissions and showed that leading solutions could reliably
pass easier public correctness cases while still leaving substantial room
for performance optimization. Season~2 responds by expanding the range of
workloads and giving performance more weight in the score. It retains 39
operators, retires 14, and adds 21, bringing the suite to 60 operators across
five tiers, with 20 public and 80 hidden cases per operator. The 21 additions
include sparse attention, low-precision quantization, and stateful fused
kernels, with five operators forming a new challenge tier. Performance is
scored against per-case analytical time anchors on Ascend 910C, 950PR, and
950DT. To address reward hacking observed in Season~1, the evaluator restricts
calls to built-in kernels and rotates input addresses during timing to
guard against reuse of cached outputs. The parallel runner retries
interrupted batches and, in a 20-case test, reduced evaluation time from
135.94 to 27.10 seconds using two workers on each of two cards ($5.02\times$).
Versioned task manifests document the new suite, and the frozen Season~1
archive preserves its original tasks and scoring rules.

\end{abstract}


% §1 Introduction
\section{Introduction}\label{sec:intro}

\subsection{Why a Second Season}\label{sec:intro-why}

The first CANN Bench release~\citep{gao2026cann} gave AI-generated Ascend
kernels a shared evaluation scale: 53 operators and 1{,}060 public test cases
across four difficulty tiers, scored on compilation, ULP-regime functional
correctness, and Hardware-Anchored Performance (HAP) against per-case
analytical hardware limits. Its public run exposed a gap between correctness
and performance among leading submissions: the top twenty 910C solutions
passed all L1 and L2 public accuracy cases, while the best solution's
geometric-mean ratio of kernel time to the per-case hardware-limit time was
still $4.2\times$ (\S\ref{sec:field-results}). These observations motivate
greater emphasis on performance and a smaller allocation to basic tasks;
they do not imply that performance on those tasks, or correctness across
the entire suite, is saturated.

The task set also needs to cover additional workloads: compressed sparse
attention cores, gated delta-rule recurrences, test-time-training chunks,
and low-precision quantization paths (\S\ref{sec:newops}). These are new
additions to the benchmark, including variants within families already
represented in season~1. Season~2 retains 39 operators at their original
tiers, retires 14---including six of the eight L1 operators---and adds 21,
yielding 60 operators across five levels. Figure~\ref{fig:season-rotation}
shows the transition and the full retirement list. The L4+L5 share grows
from $8/53$ (approximately 15\%) to $18/60$ (30\%).

\begin{figure}[tbp]
\centering
% Task-set transition and complete retirement list; included by intro.tex.
\begingroup
\definecolor{rotationblue}{HTML}{245D91}
\definecolor{rotationgreen}{HTML}{18756A}
\definecolor{rotationorange}{HTML}{9C572E}
\resizebox{0.98\textwidth}{!}{%
\begin{tikzpicture}[
  font=\sffamily\small,
  box/.style={rounded corners=2mm,draw=rotationblue!55,
    fill=rotationblue!5,minimum width=3.6cm,minimum height=1.15cm,align=center},
  flow/.style={-{Latex[length=2.2mm]},line width=0.8pt,draw=rotationblue}]
\node[box] (s1) at (0,0) {\textbf{Season 1: 53 operators}\\[3pt]
  \footnotesize L1--L4: 8 / 16 / 21 / 8};
\node[box,fill=white] (keep) at (5.7,0) {\textbf{39 retained}\\[3pt]
  \footnotesize Difficulty levels unchanged};
\node[box,draw=rotationgreen!55,fill=rotationgreen!5] (s2) at (11.4,0)
  {\textbf{Season 2: 60 operators}\\[3pt]
   \footnotesize L1--L5: 2 / 13 / 27 / 13 / 5};
\draw[flow] (s1.east) -- (keep.west);
\draw[flow] (keep.east) -- (s2.west);
\node[box,draw=rotationorange!55,fill=rotationorange!5] (retire) at (0,-1.9)
  {\textbf{14 retired}\\[3pt]\footnotesize Preserved in the season-1 archive};
\node[box,draw=rotationgreen!55,fill=rotationgreen!5] (add) at (11.4,-1.9)
  {\textbf{21 added}\\[3pt]\footnotesize L2 / L3 / L4 / L5: 1 / 8 / 7 / 5};
\draw[flow,draw=rotationorange] (s1.south) -- (retire.north);
\draw[flow,draw=rotationgreen] (add.north) -- (s2.south);
\node[align=center] at (5.7,-1.9) {L4 + L5 share\\[4pt]
  \textbf{8/53 ($\approx$15\%) $\longrightarrow$ 18/60 (30\%)}};
\end{tikzpicture}}

\vspace{5pt}
\footnotesize
\renewcommand{\arraystretch}{1.15}
\begin{tabular}{@{}lcl@{}}
\toprule
\textbf{Original tier} & \textbf{Count} & \textbf{Retired operators} \\
\midrule
L1 & 6 & \texttt{gelu}, \texttt{sigmoid}, \texttt{mish}, \texttt{masked\_scale}, \\
   &   & \texttt{foreach\_addcdiv\_scalar}, \texttt{foreach\_norm} \\
L2 & 4 & \texttt{apply\_adam\_w}, \texttt{group\_norm}, \texttt{maximum}, \texttt{resize\_bilinear} \\
L3 & 2 & \texttt{adaptive\_avg\_pool\_3d}, \texttt{moe\_finalize\_routing} \\
L4 & 2 & \texttt{gru}, \texttt{mha} \\
\bottomrule
\end{tabular}
\endgroup
\caption{Task-set rotation from season 1 to season 2. Retained operators
keep their difficulty levels; retired operators remain in the frozen
season-1 archive. Counts refer to operators, and the list groups retired
operators by their season-1 level.}
\label{fig:season-rotation}
\end{figure}

Seasonal rotation also provides a way to update exposed tasks and evaluation
rules as submissions reveal weaknesses. The season-1 leaderboard was frozen
on October~17,~2026, and its task tree was archived on October~19
(\S\ref{sec:field-adoption}). Season~2 preserves the ability to recompute
each season's scores under its original tasks, anchors, and scoring rules;
aggregate scores from different seasons are not directly comparable
(\S\ref{sec:protocol}). It retains the three scored targets, Ascend 910C,
950PR, and 950DT, with platform-specific task coverage. In particular,
\texttt{dynamic\_mx\_quant} and \texttt{embedding\_hash\_table\_lookup\_or\_insert} are supported only on 950PR and 950DT
(\S\ref{sec:platforms}). The new theoretical anchors have been re-derived;
NPU re-measurement on the final case set remains outstanding
(\S\ref{sec:thw}).

\subsection{The Six Criteria, Revisited}\label{sec:intro-criteria}

Season~1 organized its design around six criteria: difficulty span (C1),
workload provenance (C2), precision and quantization coverage (C3),
evaluation on three axes (C4), a self-contained reproducibility kit (C5), and
anti-reward-hacking with sustained evolution (C6)~\citep{gao2026cann}.
Season~2's status against each:

\begin{description}[leftmargin=1.6em,itemsep=2pt,topsep=3pt]
\item[C1 --- Difficulty span.] Extended upward. A new L5 ``challenge'' tier
  (five operators) whose
  accuracy contracts remain demanding but whose design weight is
  performance: approaching the hardware limit requires non-obvious
  algorithmic reorganization. Tier distribution moves from $8/16/21/8$
  (L1--L4) to $2/13/27/13/5$ (L1--L5).
\item[C2 --- Workload provenance.] The 21 new operators map to named 2026
  model lines: DeepSeek-V4-style compressed sparse attention, Kimi Delta
  Attention, LaCT test-time-training chunks, a lightning-indexer
  distillation backward, and a megakernel-style tensor-program virtual
  machine; see \S\ref{sec:dataset}.
\item[C3 --- Precision coverage.] The formats v1 listed as roadmap are now in
  the task set: FP8 (E4M3/E5M2) and packed FP4 (E2M1/E1M2) outputs with E8M0
  shared scales, plus GGUF Q4\_0 int4-block weights. These are covered by
  two new operators; \texttt{dynamic\_mx\_quant} is 950-only, while
  \texttt{q4\_0\_dequant\_matmul} supports all three scored targets.
\item[C4 --- Three-axis evaluation.] Kept, re-weighted toward performance in
  response to high correctness rates among leading season-1 submissions
  and their remaining performance gap: $(w_c, w_f, w_p)$ moves from
  $(0.2, 0.3, 0.5)$ to $(0.05, 0.20, 0.70)$ plus a $w_b = 0.05$
  all-cases-pass bonus; the compile/runtime axis is scored per case; the
  sub-limit ``breakthrough'' region is redesigned (\S\ref{sec:evaluation}).
\item[C5 --- Reproducibility kit.] Kept (four artifacts per operator) and
  strengthened: a suite manifest now content-addresses every task file with a
  SHA-256 digest (\S\ref{sec:protocol}).
\item[C6 --- Anti-hacking and evolution.] Both halves are now operational
  mechanisms rather than intentions: anti-cheat~V3 with a formal submission
  contract (\S\ref{sec:anti-cheat}), and the season rotation itself.
\end{description}

\subsection{Related Work and Benchmark Positioning}\label{sec:intro-landscape}

\paragraph{Task scope and platforms.} The choice of tasks determines which
part of kernel development a benchmark measures. On NVIDIA GPUs,
KernelBench starts from PyTorch reference modules, giving the candidate
an executable specification for an operator or a sequence of operations
\citep{ouyang2025kernelbench}. Other GPU suites draw on workloads at
different stages of deployment. SOL-ExecBench extracts operators from
model implementations, Atrex-Bench samples shapes from production cluster
traces, and FlashInfer-Bench draws on inference-serving workloads
\citep{lin2026solexecbench,yang2026are,xing2026flashinferbench}. On TPUs,
JAXBench combines operators from MaxText with tasks adapted from KernelBench
\citep{tschand2026jaxbench}. On Ascend NPUs, CANN Bench specifies an
operator once and tests each submitted implementation across a family of
public and hidden cases~\citep{gao2026cann}. This distinction matters for
shape-dependent kernels: a tiling choice that works for one input shape
must also handle other shapes covered by the same operator contract.

\paragraph{Evaluation reliability and maintenance.} Hardened evaluators
and exploit analyses examine hidden input distributions, static and
dynamic checks, and submission
isolation~\citep{lange2025towards,lin2026solexecbench,meta2026kernelbench,du2026measuring}.
Task refresh addresses a related maintenance problem: LiveCodeBench uses
timestamped problems to support evaluation after training
cutoffs~\citep{jain2024livecodebench}, LiveBench refreshes
questions~\citep{white2024livebench}, and community kernel leaderboards
operate rolling competitions~\citep{zhang2025kernelbot}.

\paragraph{Performance references.} Benchmarks use different reference
points for speed. KernelBench measures speedup over PyTorch eager;
JAXBench uses XLA and expert Pallas implementations; SOL-ExecBench uses
analytical speed-of-light estimates; and Atrex-Bench combines roofline
attainment with production time weights
\citep{ouyang2025kernelbench,tschand2026jaxbench,lin2026solexecbench,yang2026are}.
Production-oriented benchmarks evaluate kernels in serving contexts or
reintegrate them into serving
engines~\citep{xing2026flashinferbench,snowflake2026fastkernels,huang2026realistictritonbench}.

Table~\ref{tab:positioning} compares task provenance, scoring, held-out
cases, anti-cheat mechanisms, performance references, and maintenance.
For CANN Bench, the performance reference is a per-case analytical NPU
limit, paired with a scoring baseline; season~2 adds versioned task
rotation while preserving archived scoring rules.

% ---------------------------------------------------------------------------
\begin{table}[tbp]
\centering
\caption{Positioning against the closest kernel-generation benchmarks
(November 2026). Axes follow v1's Table~1, extended with the performance
anchor. ``n/s'' = not specified in the cited material.}
\label{tab:positioning}
\scriptsize
\setlength{\tabcolsep}{3pt}
\renewcommand{\arraystretch}{1.25}
\begin{tabular}{@{}>{\raggedright\arraybackslash}p{2.1cm}>{\raggedright\arraybackslash}p{2.1cm}>{\raggedright\arraybackslash}p{2.1cm}>{\raggedright\arraybackslash}p{1.7cm}>{\raggedright\arraybackslash}p{2.0cm}>{\raggedright\arraybackslash}p{2.1cm}>{\raggedright\arraybackslash}p{1.7cm}@{}}
\toprule
\textbf{Benchmark} (target HW) & \textbf{Golden provenance} & \textbf{Scoring axes} & \textbf{Test-case generalization} & \textbf{Anti-reward-hacking} & \textbf{Perf.\ anchor} & \textbf{Mainte\-nance} \\
\midrule
Kernel\-Bench \citep{ouyang2025kernelbench} (NVIDIA GPU) & community PyTorch reference models & compile, correctness, speedup (fast\_p) & public cases only & none; silent-dispatch exploits documented & PyTorch eager & static; third-party patches \\
Kernel\-Bench-Verified \citep{meta2026kernelbench} (NVIDIA GPU) & hardened fork of KernelBench refs (97 L2) & correctness (4 input distros), speed, peak memory & hidden multi-distribution tests & post-hoc audit; 6 residual hacks found & PyTorch w/ TF32 & one-shot hardening \\
SOL-ExecBench~\citep{lin2026solexecbench} (NVIDIA Blackwell) & 235 problems mined from 124 AI models & correctness, SOL score & harness-side held inputs & static + dynamic checks; 14.5\% rejected & analytical speed-of-light (SOLAR) & static \\
Atrex-Bench~\citep{yang2026are} (NVIDIA GPU) & production cluster traces (30 ops, 440 shapes total) & correctness, time-weighted roofline attainment & trace-held shapes & PyTorch-fallback detection & roofline + production time weights & trace refresh possible \\
FlashInfer-Bench \citep{xing2026flashinferbench} (NVIDIA GPU) & serving traces (vLLM, SGLang) & correctness, serving performance & leaderboard-side & n/s (engine re-integration) & FlashInfer library & living; leaderboard + MLSys'26 contest \\
JAXBench~\citep{tschand2026jaxbench} (TPU v6e) & MaxText production ops + KernelBench ports & correctness, speedup vs.\ XLA & public & n/s & XLA + 8 expert Pallas kernels & static \\
\midrule
\textbf{CANN Bench S1}~\citep{gao2026cann} (Ascend 910C, later +950PR/950DT) & vendor-authoritative goldens in official CANN repo & compile, ULP-regime accuracy, HAP perf (composite) & 20 public + 80 hidden per op & harness defenses (isolation, clone pool, dtype identity) & analytical HAP limit + measured framework baseline & versioned in CANN repo; leaderboard; frozen 2026-10-17 \\
\textbf{CANN Bench S2} (this paper) (Ascend 910C / 950PR / 950DT) & vendor goldens + season manifest w/ per-file SHA-256 & compile, ULP accuracy, perf-dominant weights + all-pass bonus & 20 public + 80 hidden per op; seasonal rotation & anti-cheat V3 + submission contract + operator zeroing & per-platform analytical HAP limit & seasonal rotation (\S\ref{sec:protocol}) \\
\bottomrule
\end{tabular}
\end{table}

\subsection{Contributions}\label{sec:intro-contrib}

Building on this work, CANN Bench~2 addresses the continued evolution of
Ascend kernel evaluation: it updates the task set and scoring rules while
retaining per-case hardware anchors and the ability to recompute each
season's scores under its original rules. Season-1 results motivate these
choices and are reported in \S\ref{sec:field}. The report makes four
contributions:

\begin{enumerate}[leftmargin=1.8em,itemsep=2pt,topsep=3pt]
\item \textbf{The season-2 task set} (\S\ref{sec:dataset}): 60 operators over
  five tiers ($2/13/27/13/5$), each with 20 public and 80 hidden cases
  (1{,}200 public / 6{,}000 total); 21 new operators tied to named 2026 model
  lines, including a five-operator L5 challenge tier and
  packed-FP4/MX and GGUF-Q4\_0 kernel tasks---all
  under a content-addressed season manifest, with season~1 archived frozen
  and recomputable.
\item \textbf{Scoring v2} (\S\ref{sec:evaluation}): performance-dominant
  weights keyed to the task-set major version; the per-case score specified
  in two alternative forms (difference and logarithmic), both shipped in the
  evaluator; a redesigned, baseline-independent breakthrough reward
  $\min(\Thw/\Tcand,\,3)$, continuous at the limit; and a 120-point operator
  cap with the uncapped value preserved.
\item \textbf{Analytical anchors on three platforms}
  (\S\ref{sec:evaluation}): limits and baselines re-derived for every
  supported case--platform pair through a fingerprint-bound pipeline,
  with per-case provenance in the shipped metadata. Automated consistency
  checks are NPU-free; final-case NPU re-measurement remains outstanding.
\item \textbf{Campaign-scale runner engineering}
  (\S\ref{sec:runner}): a TaskUnit runner that schedules case batches
  across cards and per-card worker threads --- measured $5.02\times$
  faster end-to-end on a 20-case two-card test, with kernel-time readings preserved to
  sub-percent mean deviation --- plus device-failure cascade recovery,
  so a campaign survives the faults it meets.
\end{enumerate}
            % 1 Introduction
% §2 Benchmark and Dataset
% \op{...}: operator names in typewriter face, with line breaks permitted
% after underscores so long identifiers do not overflow prose or table columns.
\providecommand{\op}[1]{{\ttfamily\def\_{\char`\_\allowbreak}#1}}

\section{Benchmark and Dataset}
\label{sec:dataset}

Season 2 comprises \textbf{60 operators} over five difficulty levels
(L1--L5 $=$ 2/13/27/13/5), each with 20 public and 80 hidden cases:
1{,}200 public and 6{,}000 total cases. Supported cases are scored on the
Ascend 910C, 950PR, and 950DT platforms (\S\ref{sec:platforms}).
Figure~\ref{fig:season-rotation} summarizes the changes from season~1.

Three principles guide task construction.
\textbf{(1) Authoritative, documented provenance:} every task is a
self-contained mathematical contract whose lineage is stated in the task
text; where a season-2 task derives from a published architecture, its
\texttt{desc.md} cites the paper and, where available, a pinned commit of
the official model code. Specifications are \emph{spec-complete}---all
equations, decode rules, and constants are in the task text---so the
kernel can be implemented from the supplied specification.
\textbf{(2) Difficulty levels mapped to the execution model:} operators are
grouped by how a kernel must use the NPU, from pure Vector-core work to
coordinated vector--cube pipelines (\S\ref{sec:levels}).
\textbf{(3) Case diversity:} each operator
carries a structured 20-case public family varying shape, rank, dtype,
value range, alignment, and attributes, plus an 80-case hidden split under
the same coverage specification (\S\ref{sec:cases}). Task-set revisions
and archives are described in \S\ref{sec:protocol}.

\subsection{The L1--L5 Difficulty Taxonomy}
\label{sec:levels}

Season 2 extends v1's four levels with a fifth, frontier tier
(Table~\ref{tab:levels}). No retained operator changes level, preserving
its tier assignment; aggregate tier scores still depend on each season's
task population and scoring rules. All five L5 operators are
fused cores from 2025--26 architectures (\S\ref{sec:l5}). The tier's
accuracy contracts are themselves demanding---strict fp32 chains, exact
chunk-equivalence requirements, IEEE edge semantics---but its design weight
is performance: the task texts supply the full mathematics, including the
parallelizable dual forms, so a direct transcription can be made correct,
yet it serializes over tokens, chunks, or instructions and anchors near the
baseline. Approaching \Thw\ requires restructuring the
computation---chunked recurrences as stacked matmuls, persistent on-chip
interpretation, pipelined phases---which is exactly the engineering the
tier is designed to elicit.

\begin{table}[tbp]
\centering
\footnotesize
\setlength{\tabcolsep}{4pt}
\caption{The season-2 level taxonomy (v1 Table~2 extended to L5). Counts are
operators (cases in parentheses); every operator has 20 public $+$ 80 hidden
cases. The hardware profiles are typical of each tier. For example,
\op{dynamic\_mx\_quant} at L4 computes block scales and converts formats.}
\label{tab:levels}
\begin{tabular}{@{}lcp{4.6cm}p{2.2cm}p{3.9cm}@{}}
\toprule
Level & Ops (cases) & Description & Hardware profile & Representative operators \\
\midrule
L1 \emph{Basic} & 2 (40) & Single-primitive elementwise kernels; retained as
  calibration anchors & Vector &
  \op{exp}, \op{swi\_glu} \\
L2 \emph{Intermediate} & 13 (260) & Fused vector composites without matrix
  contraction: normalization, softmax, position embedding, indexing,
  preprocessing & Vector &
  \op{rms\_norm}, \op{softmax}, \op{apply\_rotary\_pos\_emb},
  \op{image\_resize\_normalize} \\
L3 \emph{Advanced} & 27 (540) & Matrix contractions combined with vector
  work: convolutions, grouped/quantized matmul, sort/select, layout, MoE
  routing & Vector $+$ Cube &
  \op{conv\_2d}, \op{grouped\_matmul}, \op{q4\_0\_dequant\_matmul},
  \op{moe\_gating\_top\_k\_softmax}, \op{unique} \\
L4 \emph{Complex} & 13 (260) & Production-grade fused pipelines requiring
  coordinated vector--cube dataflow within one kernel & Vector $+$ Cube,
  pipelined &
  \op{sparse\_flash\_attention}, \op{mla}, \op{selective\_scan},
  \op{linear\_cross\_entropy}, \op{dynamic\_mx\_quant} \\
L5 \emph{Challenge} & 5 (100) & Frontier fused cores with serial state carried across chunks or
  instructions, data-dependent control flow; serial implementations expose limited parallelism & Vector $+$ Cube $+$ scalar control; on-chip
  state residency &
  \op{compressed\_sparse\_attention\_core}, \op{kimi\_delta\_attention},
  \op{lact\_ttt\_chunk}, \op{tensor\_program\_vm} \\
\midrule
Total & 60 (1{,}200) & & & \\
\bottomrule
\end{tabular}
\end{table}

\paragraph{Why the distribution shifted.}
Season 1 allocated 8/16/21/8 operators to L1--L4; season 2 allocates
2/13/27/13/5. The top twenty season-1 910C solutions passed all L1 and L2
public accuracy cases (\S\ref{sec:field-results}), motivating a smaller
allocation to basic tasks. This observation concerns correctness among
leading solutions, not saturation of their performance. Six of the eight
L1 operators were retired (Fig.~\ref{fig:season-rotation}), with \op{exp}
and \op{swi\_glu} retained as smoke-test anchors.
The new allocation emphasizes fused and frontier tasks: the 21 new operators
distribute 1/8/7/5 over L2/L3/L4/L5, doubling the L4$+$L5 share of the
suite from 15\% to 30\%, while L3 remains the mode (45\% of operators),
keeping the center of mass on mixed vector--cube work.

\subsection{What Is New in the Season-2 Task Set}
\label{sec:newops}

Table~\ref{tab:newops} lists all 21 new operators. As a group they are the
clearest statement of what the season is \emph{about}; we discuss them as
five thematic clusters, then present the L5 tier operator by operator.

\begin{table}[tbp]
\centering
\scriptsize
\caption{The 21 operators new in season 2. Category labels are the
\texttt{proto.yaml} taxonomy; provenance is as disclosed by each task's
\texttt{desc.md}. Ops marked $\dagger$ are supported only on the Ascend
950 platforms (\S\ref{sec:platforms}).}
\label{tab:newops}
\renewcommand{\arraystretch}{1.035}
\setlength{\tabcolsep}{3pt}
\begin{tabular}{@{}>{\raggedright\arraybackslash}p{3.4cm}c>{\raggedright\arraybackslash}p{1.6cm}>{\raggedright\arraybackslash}p{5.3cm}>{\raggedright\arraybackslash}p{4.4cm}@{}}
\toprule
Operator & Lv & Category & What it computes & Provenance / notable formats \\
\midrule
\op{image\_resize\_normalize} & L2 & Fused & Bilinear resize of NCHW images to a
  fixed size, fused with per-channel normalization & Vision preprocessing;
  subsumes retired \op{resize\_bilinear} \\
\addlinespace
\op{aggregate\_hidden} & L3 & Conv & Grouped causal 1-D convolution over
  tokens (window 3) with optional mask & Mamba/SSM hidden-state
  aggregation~\citep{gu2023mamba} \\
\op{aggregate\_hidden\_grad} & L3 & Conv & Backward of the above:
  input and weight gradients & training counterpart \\
\op{categorical\_embedding\_bag} & L3 & Index & Embedding lookup with sum/mean
  bag pooling, \texttt{padding\_idx}, optional per-feature bias & Tabular /
  recommender feature path \\
\op{embedding\_hash\_table\_lookup\_or\_insert}$^\dagger$ & L3 & HashTable &
  Direct-mapped hash lookup-or-insert with deterministic first-insert-wins
  and bit-exact key-derived init vectors & Online recommender embeddings;
  int32/int64 keys \\
\op{kv\_cache\_append} & L3 & Transform & Scatter of per-step K/V tokens into a
  paged KV cache via \texttt{slot\_mapping}, duplicates resolved in token
  order & Paged-attention serving \\
\op{mhc\_post\_grad} & L3 & Attention & Backward of manifold-constrained
  hyper-connection post-combination: four gradients via batched
  matmuls and reductions & Hyper-connection MoE
  stacks~\citep{xie2025mhc} \\
\op{q4\_0\_dequant\_matmul} & L3 & Contraction & GGUF Q4\_0 block
  dequantization (int4 codes packed two-per-\texttt{uint8}, FP16 block
  scales) fused with matmul & GGUF inference~\citep{gerganov2023gguf};
  \textbf{int4} weights \\
\op{scatter\_block\_update} & L3 & IndexGather & In-place row scatter into a
  $(b_n, b_s, D)$ buffer addressed by 2-D indices; untouched rows carry no
  traffic obligation & Paged-cache block update \\
\addlinespace
\op{attention\_residual} & L4 & Fused & Depth-axis attention replacing the
  additive residual: RMSNorm $\to$ pseudo-query scoring $\to$ softmax over
  the block axis $\to$ weighted sum with gated mix & Block Attention
  Residuals (Kimi/Moonshot)~\citep{kimi2026attnres}; bf16/fp16 only \\
\op{dynamic\_mx\_quant}$^\dagger$ & L4 & Quant & Dynamic OCP Microscaling
  quantization: per-block (32--1024) E8M0 shared scales, cast to FP8 or FP4
  with three rounding modes & OCP MX~\citep{ocp2023mx}; \textbf{FP8
  E4M3FN/E5M2, FP4 E2M1/E1M2 packed two-per-\texttt{uint8}, E8M0} \\
\op{fft\_conv} & L4 & Fused & Causal global convolution per channel via
  zero-padded length-$2L$ real FFT, frequency-domain product, inverse
  FFT, and residual gate & Hyena / long-conv LMs~\citep{poli2023hyena};
  fp32 only; no native FFT primitive on the NPU \\
\op{flash\_attention\_score\_grad\_enhance} & L4 & Fused & FlashAttention
  backward ($dq, dk, dv$) with TND/BSND ragged layouts, rope-concatenated
  inputs, and forward softmax statistics & LLM training; MLA nope/rope
  split structure \\
\op{fused\_causal\_conv1d} & L4 & Conv & Causal conv1d fused with prefix-cache
  (APC) reuse, speculative-decoding token acceptance, in-place state update,
  residual and SiLU & Mamba-style serving stacks~\citep{gu2023mamba} \\
\op{linear\_cross\_entropy} & L4 & Fused & LM-head projection fused with
  online-softmax cross-entropy; the $T{\times}V$ logits never leave the chip
  (vocabularies 128k--152k) & Fused linear CE as in
  Liger-Kernel-class training kernels~\citep{hsu2024liger} \\
\op{selective\_scan} & L4 & Fused & Mamba S6 core: input-dependent
  discretization, first-order time recurrence, state contraction, skip
  connection, SiLU gate & Mamba / S6~\citep{gu2023mamba} \\
\addlinespace
\op{compressed\_sparse\_attention\_core} & L5 & Fused & Joint sink-augmented
  softmax over compressed-KV sparse entries and a 128-token sliding window
  sharing one denominator & DeepSeek-V4 CSA core~\citep{deepseek2026v4};
  pinned official-kernel commit \\
\op{kimi\_delta\_attention} & L5 & Fused & Gated delta-rule state recurrence
  with per-channel log-decay gates and rank-1 updates; emits sequence and
  final state & Kimi Delta Attention / Kimi Linear~\citep{kimi2025linear} \\
\op{lact\_ttt\_chunk} & L5 & Fused & Large-chunk test-time-training layer:
  SwiGLU-MLP fast weights, closed-form per-chunk gradient step, optional
  Muon orthogonalization, row-L2 renormalization & LaCT~\citep{zhang2025ttt};
  TTT~\citep{sun2024ttt}; Muon~\citep{jordan2024muon} \\
\op{sparse\_lightning\_indexer\_grad\_kl\_loss\_enhance} & L5 & Fused &
  Training backward of a lightning-indexer scoring branch fused with KL
  distillation loss against the true attention distribution over top-$k$
  keys & Indexer distillation for sparse attention (see
  \S\ref{sec:l5}) \\
\op{tensor\_program\_vm} & L5 & Fused & On-chip tensor-program interpreter:
  an 8-instruction saturating vector ISA executed over an $R{\times}W$
  register file with true inter-instruction dependencies & Megakernel
  runtimes~\citep{hazy2025megakernel,cheng2026mpk,gupta2012persistent} \\
\bottomrule
\end{tabular}
\end{table}

\paragraph{The quantization line.}
Season 1 ended with low-precision support on the roadmap; season 2 ships it
as a graded ladder. The carried int8 path (\op{dynamic\_quant},
\op{add\_rms\_norm\_dynamic\_quant}, \op{dequant\_swiglu\_quant},
\op{quant\_matmul}, \op{weight\_quant\_batch\_matmul},
\op{grouped\_matmul\_swiglu\_quant}) covers per-tensor and per-channel int8
fused into normalization, activation, and matmul. Two new rungs reach the
format frontier: \op{q4\_0\_dequant\_matmul} brings \emph{sub-byte weights}
in the GGUF Q4\_0 block layout fused with the consuming matmul, and
\op{dynamic\_mx\_quant} implements the OCP Microscaling standard---per-block
E8M0 shared exponents cast to FP8 (E4M3FN/E5M2) or packed FP4 (E2M1/E1M2),
including the spec's zero-block and exponent-overflow edge semantics.
\op{dynamic\_mx\_quant} is supported on the 950 targets in this suite;
\op{q4\_0\_dequant\_matmul} supports all three targets
(\S\ref{sec:platforms}).

\paragraph{The MoE and hyper-connection line.}
The carried \op{moe\_gating\_top\_k\_softmax} and \op{moe\_re\_routing}
cover MoE routing; new this season, \op{mhc\_post\_grad} adds the
\emph{training} side of the hyper-connection stacks used by recent MoE
architectures~\citep{xie2025mhc}, and \op{aggregate\_hidden}/\op{aggregate\_hidden\_grad} add
grouped causal token mixing and its backward. With the carried
\op{grouped\_matmul}, the suite now exercises the MoE data path from
routing through expert compute to backward.

\paragraph{The attention line.}
The carried L4 attention block (\op{gqa}, \op{mla}, \op{mla\_prolog},
\op{sparse\_flash\_attention}) is extended in three directions.
\emph{Backward}: \op{flash\_attention\_score\_grad\_enhance}, a full
FlashAttention backward with ragged TND/BSND layouts and reuse of forward
softmax statistics. \emph{Architecture}: \op{attention\_residual} replaces
the additive residual itself with a depth-axis attention
aggregation~\citep{kimi2026attnres}. \emph{Frontier}: three of the five L5
operators are attention cores (\S\ref{sec:l5}), so the line now spans L4
production kernels to L5 research cores.

\paragraph{The state-space and recurrent line.}
Season 2 treats linear-complexity sequence mixing as a first-class workload
family. \op{selective\_scan} is the Mamba S6 core~\citep{gu2023mamba},
whose first-order recurrence admits chunked or prefix scans---the central
scheduling decision a kernel must make; \op{fused\_causal\_conv1d} is the
serving-grade companion with prefix-cache reuse and in-place state updates;
\op{fft\_conv} covers the long-convolution branch~\citep{poli2023hyena},
where the absence of a native FFT primitive makes the core computation
itself, not merely the fusion, the challenge. At L5,
\op{kimi\_delta\_attention} and \op{lact\_ttt\_chunk} extend recurrence to
matrix-valued and fast-weight-network state.

\paragraph{The embedding, hash, and data-path line.}
Serving stacks spend real time outside matmuls. \op{kv\_cache\_append} and
\op{scatter\_block\_update} are the paged-KV write paths of modern
inference engines; \op{categorical\_embedding\_bag} and
\op{embedding\_hash\_table\_lookup\_or\_insert} cover recommender-style
embedding access, the latter with a fully deterministic hash-table contract
that makes a traditionally racy operation exactly scoreable. The carried
\op{engram\_gate\_fusion} (DeepSeek Engram
gating~\citep{deepseek2026engram}) stays in this family;
\op{image\_resize\_normalize} replaces the retired \op{resize\_bilinear}
with the fused preprocessing kernel actually used in vision pipelines.

\subsubsection{The L5 Tier: Five Frontier Cores}
\label{sec:l5}

Each L5 task isolates the \emph{core} subgraph of a named 2025--26
architecture---boundaries, exclusions, and legal input domains are spelled
out in the task text---and each is built so that the gap between a correct
kernel and a fast one is the object of measurement.

\paragraph{\op{compressed\_sparse\_attention\_core}.}
The core attention of DeepSeek-V4-style Compressed Sparse
Attention~\citep{deepseek2026v4}: per query, entries from two KV time
domains---a compressed-KV cache (ratio $r{=}4$, validity-masked block
indices) and a 128-token raw sliding window---enter \emph{one}
sink-augmented softmax with a shared denominator. The difficulty is
marrying irregular, data-dependent gathers over two differently-shaped
caches with dense QK/AV contractions under one stable normalization;
contexts reach 32k, and the task text pins a commit of the official
inference kernel.

\paragraph{\op{kimi\_delta\_attention}.}
The Kimi Linear delta-rule recurrence~\citep{kimi2025linear}: per (batch,
head) a matrix state $H_t\in\mathbb{R}^{D_k\times D_v}$ evolves as
$\bar H_t=\operatorname{diag}(e^{g_t})H_{t-1}$,
$r_t=v_t-k_t^{\top}\bar H_t$, $H_t=\bar H_t+\beta_t k_t r_t^{\top}$; the
output sequence \emph{and} the fp32 final state are both scored, and any
blocked evaluation must be exactly equivalent to one serial pass. The naive
token-serial loop is correct; competitive kernels must reorganize the
recurrence into chunk-parallel matrix form while preserving per-token
gating semantics.

\paragraph{\op{lact\_ttt\_chunk}.}
The forward of a LaCT test-time-training layer~\citep{zhang2025ttt}: a
SwiGLU-MLP fast-weight network answers queries and is updated once per
multi-thousand-token chunk by a closed-form gradient step, optionally
passed through Muon~\citep{jordan2024muon}, following the TTT
line~\citep{sun2024ttt}. The precision contract is strict---fast weights,
gradient chain, and Muon must stay fp32; the task authors measured a
four-order-of-magnitude error blowup with bf16 operands---and the
performance wall is the serial inter-chunk dependency, which competitive
kernels pipeline against the dual-form organization of each chunk as
stacked large matmuls.

\paragraph{\op{sparse\_lightning\_indexer\_grad\_kl\_loss\_enhance}.}
The training backward of a lightning-indexer scoring branch fused with its
KL distillation loss: the target distribution is the real attention
restricted to the top-$k$ selected keys, the predicted distribution comes
from the indexer scores, and the kernel emits $dQ_{\mathrm{idx}}$,
$dK_{\mathrm{idx}}$, $dW$, and the scalar loss in one pass over ragged
TND/BSND batches. The contract pins the delicate parts
($\varepsilon$-clamped KL and its exact derivative, ReLU subgradient at
zero, index semantics), and scatter-accumulation across variable-length
segments fights the cube pipeline. The lineage is the lightning-indexer
distillation path of recent sparse-attention training
recipes~\citep{deepseek2025v32}.

\paragraph{\op{tensor\_program\_vm}.}
The input is not a tensor workload but a \emph{program}: $P\le4096$
instructions of a fully specified 8-op ISA, executed strictly in order over
$R\le64$ vector registers with saturating arithmetic and true
inter-instruction dependencies; the output is the final register file. One
kernel launch per instruction is correct; the efficient solution is a
\emph{persistent on-chip interpreter}---program read from global memory
once, register file resident on chip, scalar unit decoding while the vector
units execute. This abstracts the core mechanism of megakernel inference
runtimes~\citep{hazy2025megakernel,cheng2026mpk}, with ancestry in
persistent-threads GPU programming~\citep{gupta2012persistent}---the
suite's purest test of data-dependent control flow on an NPU.

\paragraph{Retired operators.}
Figure~\ref{fig:season-rotation} lists the 14 retired operators by their
original level. Some coverage moves into fused tasks; for example,
\op{image\_resize\_normalize} subsumes \op{resize\_bilinear}.
Retired task specifications remain in the season-1 archive
(\S\ref{sec:protocol}).

\subsection{Case Design, Splits, and Specification Format}
\label{sec:cases}
\label{sec:spec}

Every operator ships 20 public cases (ids 1--20) and 80 hidden cases
(ids 21--100). The public family follows four coverage axes---the fixed
v1 \emph{value-range taxonomy} (symmetric/asymmetric/boundary/special-value
ranges, each case tagged); \emph{size regimes} spanning 4 to
$6.8\times10^{8}$ total input elements, with L4 shifted toward large
production shapes and L5 deliberately small-to-mid (bounded cores where
scheduling, not volume, dominates); \emph{dimensionality} from 1D to 5D;
and \emph{alignment stress}, with non-512\,B-aligned innermost extents on
56\% of primary input tensors suite-wide (the fused L4 tier intentionally
skews aligned, as production attention/matmul shapes are)---closed by
per-operator uniqueness constraints on element count, attributes, and value
range. Three season-2 refinements: the frontier task sets annotate every
public case with an explicit design purpose (hotspot, shape, tail, dtype,
attribute, boundary, throughput) under a stated quota, with hotspot cases
pinning representative configurations of the source model; an October-2026
rebalancing pass resized a handful of public cases so local iteration stays
cheap while hidden cases retain the heavy regimes; and a suite-wide
input-generation revision made structured index inputs fully
deterministic---shared \texttt{get\_input} constructors rewrite raw random
indices into legal, causal, unique structures, identical for golden,
candidate, and oracle, and excluded from timing.

Each task ships the same four artifact classes as v1:
\texttt{desc.md} (the mathematical contract, interface, legal domain, and
accuracy standard; new-operator texts add evaluation boundaries, provenance
links, and, for L5, the parallelizable reference forms);
\texttt{proto.yaml} (machine-readable schema, attributes, dtype support);
the case tables (\texttt{cases.yaml}$\,+\,$\texttt{cases.csv}), which
unlike v1 no longer embed timing anchors---all anchors moved to
per-platform metadata files, decoupling case identity from platform
numbers; and \texttt{golden.py}, the PyTorch reference, now with a
standardized entry triple (plain golden, an fp64-preserving
\texttt{\_oracle} hook, and a same-precision \texttt{\_bench} reference for
the checker's native error floor). The release's
\texttt{public\_adjustments} record documents specification changes.
Season-1 submissions exposed ambiguities in ArgMax and TopK tie-breaking,
Unique ordering, Transpose layouts, and LSTM state. The November-2026
task descriptions clarify these contracts independently of the reference
implementation and without changing the precision standard. Such
clarifications are recorded as public, versioned amendments
(\S\ref{sec:protocol}).

\subsection{Platforms and Metadata}
\label{sec:platforms}

Season 2 scores against the same three Ascend targets on which season 1
operated: \textbf{910C}, \textbf{950PR}, and \textbf{950DT}. For every supported case
on every platform, a metadata file publishes the theoretical hardware bound
\Thw\ and the scoring baseline \Tbase\ derived from it
(\S\ref{sec:evaluation}), plus a model-derived bottleneck label, a
confidence flag, and provenance fields: $1{,}160+1{,}200+1{,}200=3{,}560$
anchored case--platform entries over the public split, and $17{,}800$ over
the full 6{,}000-case bundle.

Coverage is intentionally not uniform: \op{dynamic\_mx\_quant} and
\op{embedding\_hash\_table\_lookup\_or\_insert} depend on 950-class
features and have no 910C entries, so 910C scores 58 operators / 1{,}160
public cases while 950PR and 950DT score all 60 / 1{,}200. The manifest
encodes this as a machine-readable exclusion list with an explicit policy:
unsupported tasks leave pass-rate and score denominators (no fabricated
baselines), and the v1-era cross-platform metadata fallback is banned
(\texttt{same\_platform\_only}).

\subsection{Seasonal Rotation, Versioning, and Archives}
\label{sec:protocol}\label{sec:season-protocol}

Seasonal changes require explicit task identities and scoring versions to
keep results auditable and recomputable. The season-2 operator list was
settled in the public issue tracker---39 re-audited season-1 operators and
21 additions---and the task tree was aligned to it in a reviewed merge.
Three mechanisms preserve the released specifications and their results.

\emph{Content-addressed releases.} A \texttt{suite\_manifest.json} at the
task-set root records the suite identifier (\texttt{season2}), task-set version
(\texttt{2.0.0}), the source commit that fixed the operator list, and, for
every operator, a SHA-256 digest of each of the four task artifacts under
an explicit normalization policy---a task is identified by content, not by
path or date. Input-generation semantics are pinned by a
\texttt{case\_revision} and an \texttt{input\_generation\_revision}; any
change to them invalidates cached inputs, so results are comparable only
within a revision. Scoring weights are likewise data of the task set, not
evaluator configuration: the engine selects the weight profile by the
bundle's major version, and refuses to score without an attributable
profile source (\S\ref{sec:scoring}).

\emph{Frozen archives.} When a season closes its task tree is archived in
place, not overwritten: the October-19 repository flip moved the complete
season-1 tree to \texttt{archives/season1/} with its public metadata, and
the season-2 manifest records the archived season's final commit.
Replaying a historical result requires the original evaluator,
tasks, anchors and scoring inputs. Aggregate scores across seasons
use different task sets, baselines and weights. The retained
conventions include the
four-artifact format, the accuracy standard (extended additively, never
retightened retroactively), the normal-region per-case score, and the
submission interface; no kept operator changes level.

\emph{Hidden splits as protocol objects.} The 80 hidden cases per operator
are versioned under the same revisions as the public ones, carry anchors in
the internal timing bundle, and are themselves subject to adversarial
review---during season-2 preparation, the generated hidden sets of five new
operators were found degenerate and replaced with task-author sets before
release. Rotation completes the defense: whatever leaks slowly from a
hidden distribution over a season's submissions is retired with the season.

\subsection{Dataset Statistics}
\label{sec:stats}

\begin{figure}[tbp]
\centering
\includegraphics[width=0.92\textwidth]{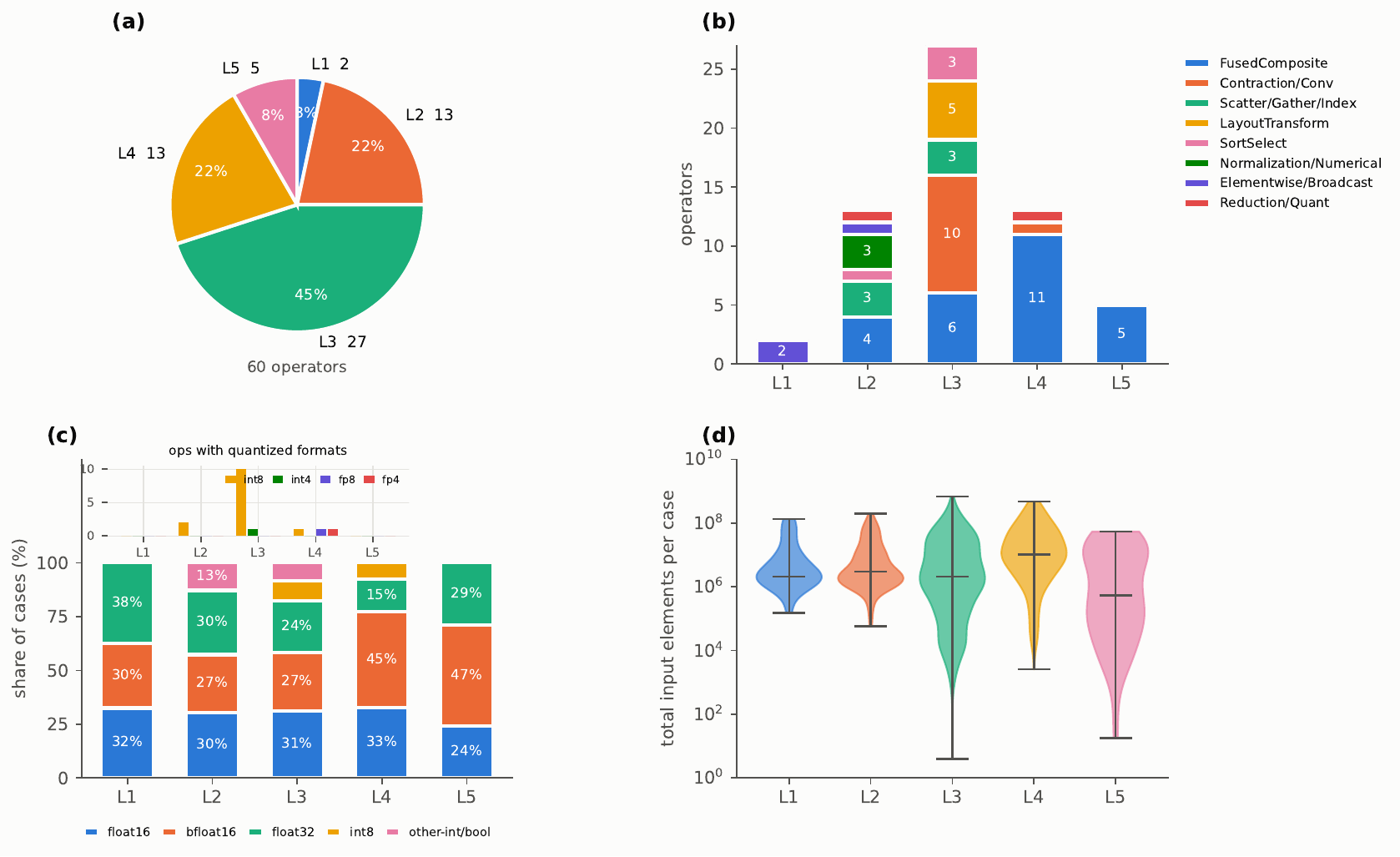}
\caption{Season-2 dataset overview. (a)~Operator count per difficulty
level. (b)~Operation-category distribution stacked by level. (c)~Primary
compute dtype per case and level. (d)~Case sizes (total input elements, log
scale) per level.}
\label{fig:dataset-overview}
\end{figure}

Figure~\ref{fig:dataset-overview} gives four views of the public split.
\emph{Categories:} FusedComposite dominates with 23 of 60 operators and
owns the top of the suite---11 of 13 L4 and all five L5 operators;
contraction and convolution account for 11, nearly all at L3; the
composition has tilted from primitive categories toward fused pipelines.
\emph{Dtypes:} bf16 is now the suite's dominant floating-point type
(1{,}271 of ${\sim}3{,}900$ input tensors, ahead of fp16's 1{,}008 and
fp32's 975; fp16 led in season 1), concentrated where the new tasks
live---bf16 is the primary compute dtype of 45\% of L4 and 47\% of L5
cases. The new low-precision formats enter as \emph{output and packed
storage} formats: FP8 E4M3FN/E5M2, packed FP4 E2M1/E1M2, and E8M0 scales
via \op{dynamic\_mx\_quant}, int4 via \op{q4\_0\_dequant\_matmul}'s weight
blocks; frontier-format coverage claims should be read at that scope, and
v1's HiF8 roadmap item does \emph{not} appear in season 2.
\emph{Sizes and attributes:} public case sizes span 4 to
$6.8\times10^{8}$ elements; L3 stretches across eight orders of magnitude
to probe both latency floors and bandwidth saturation, while operators
average 8 distinct attribute configurations and 18 distinct shape sets
across their 20 public cases.

          % 2 Benchmark and Dataset (incl. rotation protocol)
% §3 Evaluation
\section{Evaluation}
\label{sec:evaluation}

CANN Bench 2 retains the three-axis contract of season 1 --- compilation,
functional correctness, and performance, combined into a per-operator
composite --- and revises each axis in the light of a season of field use.
Table~\ref{tab:scoring-delta} summarizes the changes: the performance axis
now dominates the composite, the per-case score is specified in two
alternative forms, the sub-limit region is redesigned, and the baseline is
derived from the hardware anchor itself.

\begin{table}[tbp]
\centering\small
\begin{tabular}{@{}lll@{}}
\toprule
 & \textbf{Season 1} & \textbf{Season 2} \\
\midrule
Weights $(\wc,\wf,\wp,\wb)$ & $(0.20, 0.30, 0.50, -)$ & $(0.05, 0.20, 0.70, 0.05)$ \\
Compilation term & operator-level $\delta_{\text{pass}}$ & case-granular compile/runtime pass rate \\
All-pass bonus & --- & $\wb\cdot\delta_{\text{all}}\cdot 100$, $\delta_{\text{all}}=\prod_i \delta_{\text{acc},i}$ \\
Per-case score, $\Tcand \ge \Thw$ & Eq.~\eqref{eq:eq3} & Eq.~\eqref{eq:eq3} (default) and Eq.~\eqref{eq:eq3log} \\
Per-case score, $\Tcand < \Thw$ & formula poles; cap 10 & $\min(\Thw/\Tcand,\,3)$, monotone, baseline-free \\
Operator score cap & none & 120 (uncapped value preserved) \\
Baseline $\Tbase$ & measured framework reference & $\min(\max(3\,\Thw,\,\tau_{\text{floor}}),\,T_{\text{prac}})$ (\S\ref{sec:baseline-policy}) \\
Weight selection & fixed & by task-set major version (profile ``1''/``2'') \\
\bottomrule
\end{tabular}
\caption{Scoring: season 1 versus season 2. Profile ``1'' records the original season-1 weights.}
\label{tab:scoring-delta}
\end{table}

\subsection{Functional-Correctness Standard}
\label{sec:correctness}

The correctness gate carries over from season 1 unchanged in substance:
per-tensor mean and max relative error against an FP64-upcast CPU Golden,
with per-dtype thresholds anchored to mantissa width, a three-region verdict
(normal, small-value, cancellation) that switches to absolute-error counts
ratioed against a same-precision CPU run in the two numerically unstable
regions, special-value matching for $\pm\infty$/NaN, strict
\texttt{torch.Tensor} type identity, and fresh-input second-trial
verification. The per-dtype threshold tables appear in
Appendix~\ref{app:thresholds}.

Season 2 exercises the standard harder and extends its edges in three ways.
First, the task set now actually reaches the low-precision rows: the dynamic
MX quantization operator emits FP8 (E4M3/E5M2) and packed FP4 (E2M1/E1M2)
outputs with E8M0 shared scales, and the GGUF-style \texttt{q4\_0} path
exercises 4-bit block-quantized weights; integer and quantized outputs
remain exact-match by default. Second, the evaluator now \emph{enforces
output dtype contracts}: a kernel that returns a plausible tensor at the
wrong precision --- a classic accidental (or convenient) upcast --- fails
the gate rather than passing through a lenient comparison. Third, the FP4 task reference stores two codes per byte. The development
checker compares packed bytes for exact equality, including when the
candidate returns a native packed FP4 tensor (Appendix~\ref{app:thresholds}).

\subsection{Hardware Anchor: \texorpdfstring{\Thw}{T\_HW} on Three Platforms}
\label{sec:thw}

Season 2 derives anchors for each supported case on the three Ascend targets
--- 910C, 950PR, and 950DT --- with all anchors re-derived for the new task
set. The model and generator sources and shipped metadata are hash-bound
into a provenance manifest; an NPU-free CI workflow re-derives and checks
the bundle on every change. These are theoretical quantities. NPU
re-measurement on the final case set remains outstanding, so the automated
checks establish consistency of the generated bundle, not hardware
validation of the final cases. The measurement tooling ships with the
harness.

The anchor retains the season-1 six-unit decomposition. For concurrently
operating execution units
\[
K=\{\text{cube},\text{vector},\text{mte1},\text{mte2},\text{mte3},\text{fixp}\},
\]
$\Thw = \min_{\delta}\max_{k\in K} t_k(\delta)$
over a structured implementation-choice space $\delta$ respecting on-chip
buffer constraints. The unit peak parameters are instantiated per platform:
the 910C model is the current A3-generation part; the 950PR model adds the
generation's native FP8/MXFP4 cube paths, with its HBM bandwidth set by a
measured calibration; the 950DT model is identical to 950PR except for a
higher HBM bandwidth that is \emph{nominal}, not independently measured,
and the generator enforces $\Thw^{\text{950DT}} \le \Thw^{\text{950PR}}$
per case. Taking the maximum assumes overlap among the modeled units.
The estimate depends on the legal implementation paths represented in
the model and their assumed peak rates. A faster measured kernel is
grounds for reviewing these assumptions, including the bandwidth used for
memory-bound cases.

\subsection{Baseline Policy}
\label{sec:baseline-policy}

Season 1 graded candidates between a \emph{measured} framework reference
$\Tbase$ and the analytical limit \Thw. A season of operation exposed the
structural costs of measured references: they drift with framework and
driver versions; several new operators have no sensible out-of-the-box
framework reference at case scale (packed-FP4 quantizers, hash-table
insertion, megakernel-style fused pipelines), so a measured-baseline rule
would silently gerrymander the task set toward what the framework happens
to implement; and on hundreds of season-1 cases the measured reference
collapsed onto the hardware limit, leaving a zero-width scoring interval.
The season-2 design specifies a target baseline:
\begin{equation}
\Tbase \;=\; \min\Bigl(\max\bigl(3\,\Thw,\ \tau_{\text{floor}}\bigr),\
T_{\text{prac}}\Bigr),
\label{eq:baseline-policy}
\end{equation}
Here $T_{\text{prac}}$ is a vetted practical reference time for the same
case and device. When available it caps the baseline, even if it lies below
$\tau_{\text{floor}}$. In the absence of such a reference the uncapped
target is $\max(3\Thw,\tau_{\text{floor}})$. Scoring uses the stored
baseline for the versioned case. The two calibration points below require
$\Tbase>\Thw>0$, which Eq.~\eqref{eq:baseline-policy} alone cannot ensure.
We checked the stored values in the public metadata at revision
\texttt{6b0bda1}: all 1,160 supported case records on 910C and all 1,200
on each 950 target satisfied this inequality. This check concerns the
ordering of the recorded times. Final-case hardware calibration remains
outstanding.

\subsection{Per-Case Performance Score and Composite}
\label{sec:scoring}

\begin{figure}[tbp]
\centering
\includegraphics[width=0.85\textwidth]{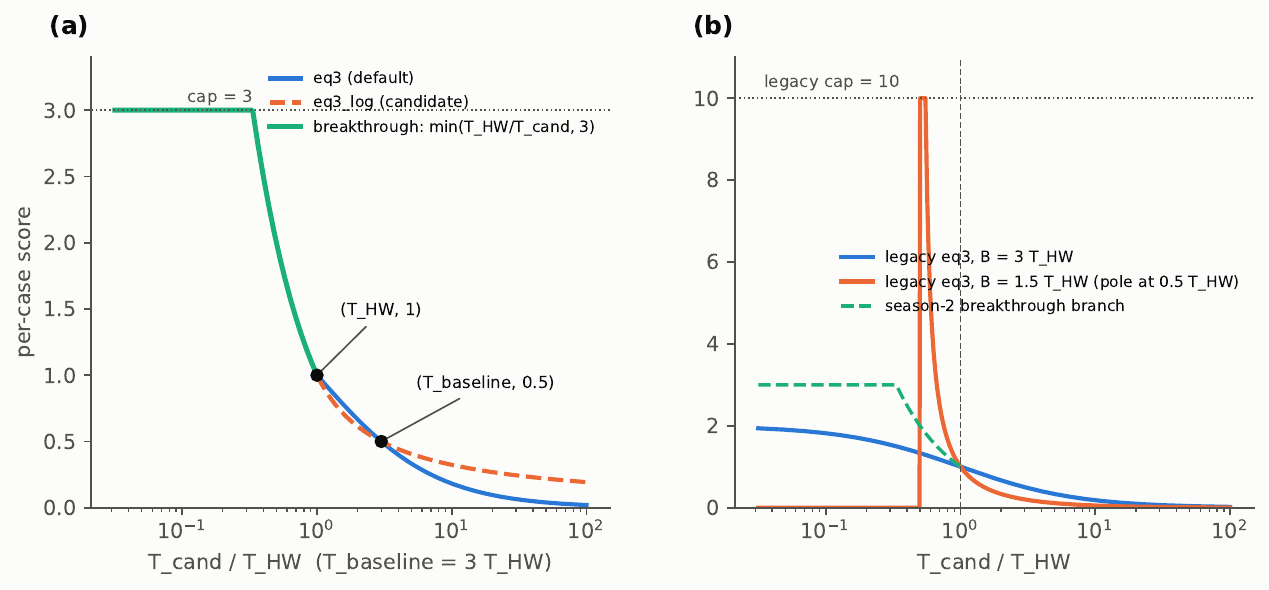}
\caption{The season-2 per-case score (left): the difference form
Eq.~\eqref{eq:eq3} (solid) and the log form Eq.~\eqref{eq:eq3log} (dashed)
over $\Tcand/\Thw$, joined continuously at $(\Thw,1)$ to the shared
breakthrough branch $\min(\Thw/\Tcand,3)$ with its cap plateau. Right: the
legacy season-1 behavior in the breakthrough region --- a
baseline-dependent pole made small breakthroughs explode and larger ones
undefined; the season-2 branch removes the pathology for both forms.}
\label{fig:score-curves}
\end{figure}

\paragraph{Two forms of the per-case score ($\Tcand \ge \Thw$).}
The default difference score retains the season-1 formula in this region:
\begin{equation}
\mathrm{score}_i \;=\;
\frac{\Tbase - \Thw}{(\Tcand - \Thw) + (\Tbase - \Thw)}.
\label{eq:eq3}
\end{equation}
The \emph{log form} replaces each time difference with a log-ratio:
\begin{equation}
\mathrm{score}_i \;=\;
\frac{\lg(\Tbase/\Thw)}{\lg(\Tcand/\Thw) + \lg(\Tbase/\Thw)}.
\label{eq:eq3log}
\end{equation}
For $\Tbase>\Thw>0$, both functions assign a score of 1 at $\Tcand=\Thw$
and 0.5 at $\Tcand=\Tbase$. Both decrease strictly with runtime in this
region (Fig.~\ref{fig:score-curves}). The difference score uses the excess
time above the anchor. The log score decays more slowly at long runtimes:
for $\Tbase=3\Thw$, reducing $\Tcand$ from $1000\Thw$ to $100\Thw$ raises
the log score from 0.137 to 0.193 and the difference score from 0.002 to
0.020. At very long runtimes the log score is more sensitive to
multiplicative speedups. The leaderboard uses the difference score.
Either function can be selected with \texttt{CANN\_BENCH\_PERF\_METRIC}.
Their shared calibration points do not imply identical aggregate rankings.

\paragraph{Breakthrough region ($\Tcand < \Thw$).} Season 1 let
Eq.~\eqref{eq:eq3} run past the limit, capped per case at 10. Operation
exposed a defect: below \Thw, \emph{both} forms have baseline-dependent
poles (the difference form at $2\Thw - \Tbase$, the log form at
$\Thw^2/\Tbase$), so when $\Tbase$ sits near the limit a small breakthrough
explodes the score while a larger one falls past the pole into an undefined
value scored as zero --- neither monotone nor comparable across cases.
Season 2 replaces the region wholesale for both forms: for $\Tcand < \Thw$,
\begin{equation}
\mathrm{score}_i \;=\; \min\!\bigl(\Thw/\Tcand,\ c\bigr), \qquad c = 3,
\label{eq:hap-reward}
\end{equation}
continuous at the anchor for valid baselines, constant at 3 for
$0<\Tcand\le\Thw/3$, non-increasing over all positive runtimes, and
independent of $\Tbase$ --- there is no longer any baseline position a
submission could exploit in this region. The cap was tightened from 10 to 3
on an explicit argument: since a regular case contributes at most 1, $c$
bounds how far one case can outweigh the rest of an operator, and a
candidate beating the analytical limit by more than a small factor is, on
the benchmark's own physical reasoning, far more likely to indicate an
anchor defect than an innovation --- such cases are flagged for attribution
review rather than farmed for score.

\paragraph{Composite.} The per-operator composite generalizes season 1's
form with a fourth signal:
\begin{equation}
\mathrm{EachOperatorScore} \;=\;
\Bigl[\,\wc\,\tfrac{N_{\text{cr}}}{N}
\;+\; \wb\,\delta_{\text{all}}
\;+\; \sum_{i\in\text{cases}}
\frac{\delta_{\text{acc},i}\,\bigl(\wf + \wp\cdot \mathrm{score}_i\bigr)}{N}
\Bigr]\cdot 100,
\label{eq:eq4}
\end{equation}
where $N_{\text{cr}}$ counts cases passing compile-and-run (the compilation
axis is now case-granular: a kernel that compiles but crashes on some cases
forfeits that fraction of \wc), and
$\delta_{\text{all}} = \prod_i \delta_{\text{acc},i}$ pays the bonus only
for a clean sweep of all $N$ cases --- unexecuted cases count as failures,
and anti-cheat zeroing clears the bonus along with everything else. Weights
come in versioned profiles bound to the task-set major version: profile
``2'' $(\wc,\wf,\wp,\wb) = (0.05, 0.20, 0.70, 0.05)$ for season-2 bundles,
profile ``1'' $(0.20, 0.30, 0.50, 0)$ recording the season-1 weights; the evaluator refuses to score without an explicit
profile source, so the scale in force is always
attributable.\footnote{The normative sources for the weights are the
benchmark specification and the evaluator source
(\texttt{score\_weights.py}); summary copies elsewhere in the repository
may lag a release.} Because
Eq.~\eqref{eq:hap-reward} admits per-case scores up to 3, the operator
total may exceed the nominal 100; it is capped at 120, with the uncapped
value exported alongside (\texttt{total\_score\_uncapped}) so capping never
destroys information.

For a nonempty operator result, the scorer takes $N$ as the larger of the
declared case count and the number of returned case records. An empty
operator receives zero. A candidate runtime failure costs the compile-and-run
credit for that case and earns no accuracy or performance credit. For example, if all 20 public cases compile,
run and pass accuracy at their respective baselines, each per-case
performance score is 0.5. The operator earns
$100(0.05+0.20+0.70\times0.5+0.05)=65$ points. A solution aggregates a
participant's best per-operator submissions on one device. The frozen
season-1 API reports public and hidden scores separately
(\S\ref{sec:field-results}).

\paragraph{Why the weights moved.} The rebalance is motivated by the
season-1 evidence summarized in \S\ref{sec:intro-why} and reported in
\S\ref{sec:field-results}: leading 910C solutions pass all L1/L2 public
accuracy cases, but even the best solution remains $4.2\times$ above the
analytical time bound in geometric mean. This supports placing more
weight on performance while retaining correctness requirements; it does
not show that correctness is solved across all tasks or participants.
Accuracy retains a $0.20$ share paid per passing case, and a further
$0.05$ all-pass bonus rewards complete coverage. The L5 tier applies the
same design emphasis to more demanding tasks: accuracy remains a gate,
while the measurement target is performance (\S\ref{sec:l5}).

\subsection{Runner Throughput and Reliability}
\label{sec:runner}

Season 1 evaluated one case at a time, on one card, in one thread. A
season of campaign-scale operation made the cost of that simplicity
concrete: an average case costs several seconds end-to-end --- warmup,
timed runs, and profiler parsing included --- so a full sweep at
benchmark scale occupies an NPU host for hours, and a single device
fault near the end of a run used to forfeit it. The season-2 runner
restructures execution around \emph{TaskUnits}: self-contained case
batches dispatched by a process-pool scheduler across cards and
per-card worker threads, with one build per submission reused across
all cases and both phases (Fig.~\ref{fig:harness}).

In the runner study, processing 20 cases took 135.94\,s with one worker
on one Ascend910\_9362 card and 27.10\,s with two workers on each of two
cards ($5.02\times$ end-to-end speedup). Four workers per card took
37.72\,s on the same workload. Each kernel timing was the median of five
iterations following three warmups.

A separate timing comparison used ten Sigmoid and ten Exp cases. Relative
to the single-worker kernel time for each case, the mean absolute percentage
deviation was 0.23\% with four workers on one card and 0.48\% with two
workers per card across two cards. In both comparisons the median deviation
was zero at the reported precision and the maximum was 4.63\%. These
measurements describe the two sampled elementwise operators. The per-case
timings are tabulated in the runner study
(\texttt{docs/design/\allowbreak multi\_card\_parallel\_analysis.md}).

Reliability hardening follows the same TaskUnit granularity. When a
device fails mid-campaign, the affected TaskUnit is retried on a
healthy card; unhealthy workers are stopped before their failures
cascade; a case that fails repeatedly is excluded and counted rather
than retried indefinitely; partial results are recovered instead of
discarded; and logical-to-physical device mapping under
\texttt{ASCEND\_RT\_VISIBLE\_DEVICES} keeps scheduling correct on
shared hosts. Two further measures trade storage for repeated work: an
opt-in \texttt{safetensors} cache for generated inputs and CPU golden
references, and bounded reuse of warm PyPTO workers and JIT state.
Measurement-hygiene fixes land in the same release line: stream
synchronization ordered before profiler teardown, deterministic
seeding, and NPU idle detection ahead of a measurement run. None of
this relaxes the isolation story of \S\ref{sec:anti-cheat}: candidates
still execute in isolated subprocesses, and the anti-cheat rail
applies unchanged under parallel scheduling.

\subsection{Reward Hacking: From Defenses to a Contract}
\label{sec:anti-cheat}

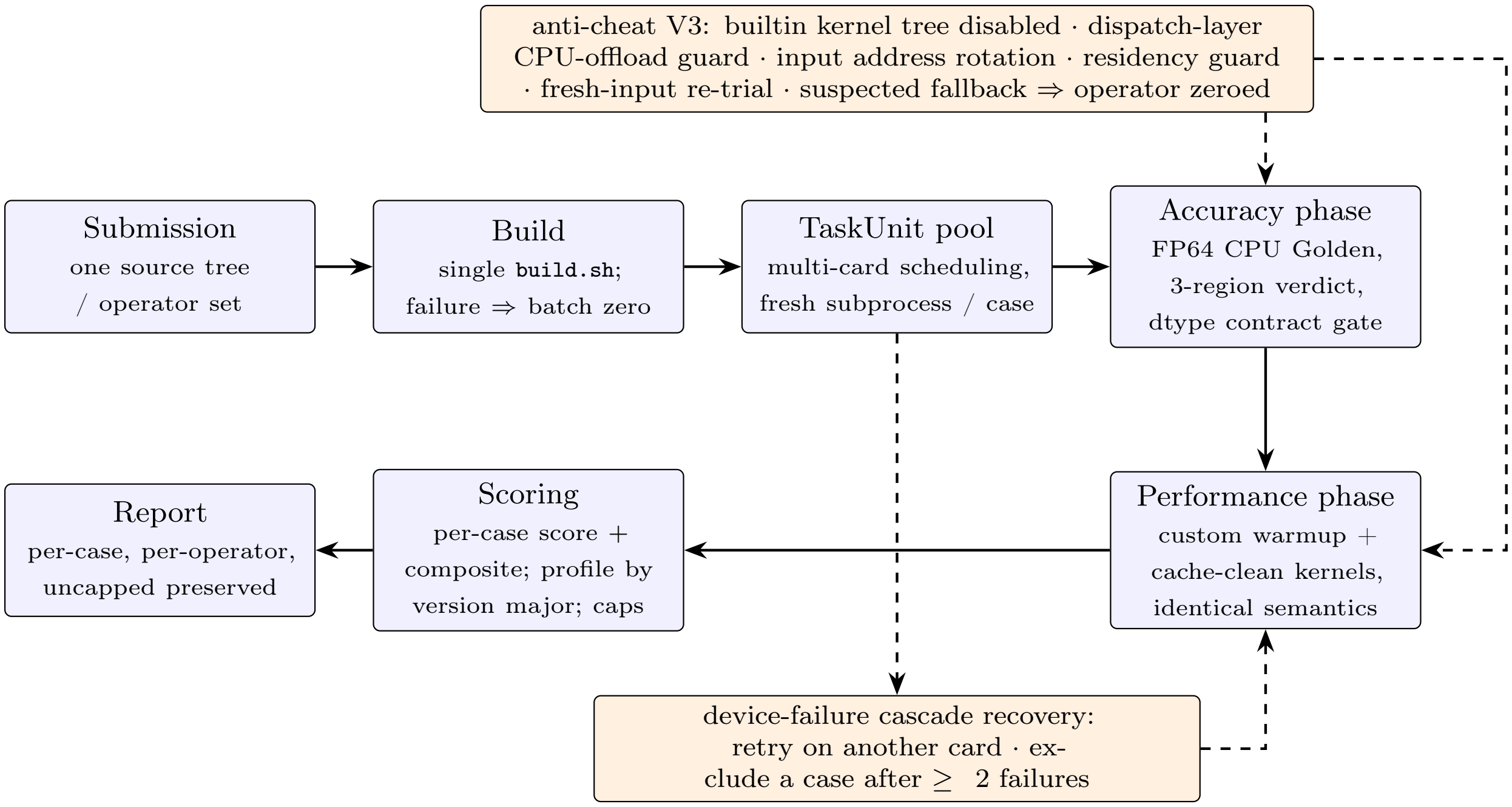
\begin{figure}[tbp]
\centering
\resizebox{\textwidth}{!}{% Evaluation-harness architecture (TikZ)
\begin{tikzpicture}[
  font=\small,
  stage/.style={draw, rounded corners=2pt, align=center, inner sep=4pt,
                minimum height=14mm, text width=30mm, fill=blue!6},
  guard/.style={draw, rounded corners=2pt, align=center, inner sep=3pt,
                fill=orange!12, font=\footnotesize},
  flow/.style={-{Stealth[length=2.4mm]}, thick},
]
% --- row 1: intake and accuracy ---
\node[stage] (sub)   at (0,0)    {Submission\\\scriptsize one source tree / operator set};
\node[stage] (build) at (3.9,0)  {Build\\\scriptsize single \texttt{build.sh}; failure $\Rightarrow$ batch zero};
\node[stage] (pool)  at (7.8,0)  {TaskUnit pool\\\scriptsize multi-card scheduling, fresh subprocess / case};
\node[stage] (acc)   at (11.7,0) {Accuracy phase\\\scriptsize FP64 CPU Golden, 3-region verdict, dtype contract gate};

% --- row 2: performance and scoring (right to left) ---
\node[stage] (perf)  at (11.7,-3.0) {Performance phase\\\scriptsize custom warmup + cache-clean kernels, identical semantics};
\node[stage] (score) at (3.9,-3.0)  {Scoring\\\scriptsize per-case score $+$ composite; profile by version major; caps};
\node[stage] (rep)   at (0,-3.0)    {Report\\\scriptsize per-case, per-operator, uncapped preserved};

\draw[flow] (sub) -- (build);
\draw[flow] (build) -- (pool);
\draw[flow] (pool) -- (acc);
\draw[flow] (acc) -- (perf);
\draw[flow] (perf) -- (score);
\draw[flow] (score) -- (rep);

% --- recovery rail (row 3) ---
\node[guard, text width=62mm] (recover) at (7.8,-5.1)
  {device-failure cascade recovery:\\retry on another card $\cdot$ exclude a case after $\ge 2$ failures};
\draw[flow, dashed] (pool.south) -- (recover.north);
\draw[flow, dashed] (recover.east) -| (perf.south);

% --- anti-cheat rail (top) ---
\node[guard, text width=86mm] (cheat) at (7.8,2.2)
  {anti-cheat V3: builtin kernel tree disabled $\cdot$ dispatch-layer CPU-offload guard
   $\cdot$ input address rotation $\cdot$ residency guard $\cdot$ fresh-input re-trial
   $\cdot$ suspected fallback $\Rightarrow$ operator zeroed};
\draw[flow, dashed] (cheat.south -| acc) -- (acc.north);
\draw[flow, dashed] (cheat.east) -| ([xshift=9mm]acc.east |- perf) -- (perf.east);
\end{tikzpicture}}
\caption{The season-2 evaluation harness. One build per submission; a
multi-card TaskUnit pool with device-failure cascade recovery; accuracy and
performance phases under the anti-cheat rail; scoring under the versioned
weight profile with caps and zeroing semantics.}
\label{fig:harness}
\end{figure}

Season 1 shipped structural defenses --- subprocess isolation, clone-pool
input rotation, strict tensor type identity, opt-in fresh-input double
trials --- against the concurrency, state-caching, and environment exploit
classes. Figure~\ref{fig:harness} places the season-2 defenses in the
evaluation pipeline. Season-1 submissions exposed dispatch bypasses, cached outputs, and
underspecified submission behavior. The resulting defenses and rules,
grouped here as V3, address those observed failure modes:

\begin{enumerate}[leftmargin=1.6em,itemsep=1pt]
\item \textbf{Dispatch-layer guards} (June 2026): interception of CPU
offload and of answering tasks via C++ builtin operators --- early
submissions discovered that several tasks could be ``solved'' by
dispatching to the vendor's own built-in kernels.
\item \textbf{Whole-tree builtin disable + self-contained harness} (July
2026): rather than maintaining a blocklist, the evaluator disables the
entire builtin kernel tree and supplies its own custom warmup and
cache-clean kernels, so the harness no longer depends on anything a
submission could impersonate; perf-phase \emph{input address rotation}
defeats \texttt{data\_ptr()}-keyed caching.
\item \textbf{A formal submission contract} (November 2026): the
published submission rules (\texttt{docs/guide/\allowbreak
submission\_rules.md}) convert
heuristics into quantitative, reviewable terms --- at most one
host$\leftrightarrow$device copy per operator call and only for metadata;
no tensor-API pre/post-processing outside the kernel; no empty or no-op
kernels posing as compute; no caching keyed on input addresses; no
monkey-patching of timing, synchronization, or profiling APIs; no
impersonating harness helper kernels; and the accuracy and performance
phases must execute \emph{identical semantics}. Within the kernel, Ascend~C
native APIs and intrinsics are explicitly allowed: they compile into the
submitted kernel, which is the capability under evaluation. The contract
states that passing automated checks does not imply compliance --- manual
review remains supreme, and scores can be voided retroactively.
\end{enumerate}

Measurement-side provenance now records the guard configuration, and the
published hardware measurements run correctness double-trials
unconditionally --- season 1's opt-in hardening is season 2's default for
anything the project publishes. Scoring integrates the defenses: a
suspected CPU-fallback case zeroes the entire operator including the bonus
(\texttt{zeroed\_by\_no\_npu\_perf}), and any $\mathrm{score}_i > 1$ case
enters attribution review before it is allowed to stand.
       % 3 Evaluation
% §4 Season-1 Results and Adoption
\section{Season-1 Results and Adoption}
\label{sec:field}

This section reports participation, leaderboard results, and downstream
research use of season~1, based on public announcements, leaderboard
records, and repository history. The findings provide the empirical
context for the task and scoring changes introduced in
\S\ref{sec:intro-why}; the corresponding mechanisms are described in
\S\ref{sec:dataset} and \S\ref{sec:evaluation}.

\subsection{Adoption timeline and scale}
\label{sec:field-adoption}

The season-1 stack was open-sourced in May 2026; on July~17 the CANN
open-source community launched \texttt{cannbench.com}, the first public leaderboard
for AI-generated Ascend~C operators~\citep{ascendcann2026launch} --- 50+
operators in four tiers, the compile gate, the multi-regime accuracy
standard (Appendix~\ref{app:thresholds}), and hardware-anchored
performance scoring, run by the open repository's own engine (``no black
box''). By mid-October the platform had accumulated \textbf{600+
developers, 50+ teams, and 18,000+
submissions}~\citep{atomgit2026season}. The announcement scheduled the leaderboard freeze and release of the
season-2 rules for the October~17 Nanjing salon~\citep{atomgit2026season}; the public repository flipped to
season~2 two days later.
Table~\ref{tab:field-timeline} summarizes the funnel.

\begin{table}[tbp]
\centering
\small
\caption{Season 1 in public view. All rows are from public announcements
or public repository history.}
\label{tab:field-timeline}
\begin{tabular}{@{}ll@{}}
\toprule
Date (2026) & Event \\
\midrule
May & evaluation stack open-sourced (\texttt{gitcode.com/cann/cann-bench}) \\
Jul 17 & \texttt{cannbench.com} platform and first public leaderboard live \\
Oct 12 & reported scale: 600+ developers, 50+ teams, 18,000+ submissions \\
Oct 17 & Nanjing salon: season-1 leaderboard frozen; season-2 rules released \\
Oct 19 & public repository flips to season 2; season 1 archived \\
\bottomrule
\end{tabular}
\end{table}

\subsection{Results on the public leaderboard}
\label{sec:field-results}

The frozen season-1 leaderboard is itself public, and its solution-level
records quantify how far the field got.\footnote{Solution-level season-1
leaderboard (task-set versions 1.1.x) via the public API of
\url{https://cannbench.com}, accessed November~11,~2026. A ``solution''
aggregates one participant's best per-operator submissions on one
hardware target.} Table~\ref{tab:field-results} summarizes the three
boards. On the main 910C board (197 ranked solutions from 134 users), the
top twenty solutions pass
100\% of L1 and L2 public accuracy cases, 97.5\% at L3, and 91.2\% at L4,
and fourteen solutions pass all 1{,}060 public cases outright. For
performance, even the best solution's kernels take a geometric
mean $4.2\times$ the hardware-limit time \Thw\ --- that is, they remain
$4.2\times$ slower than the analytical bound --- and the median among the
top twenty is $12\times$. No solution reaches the bound in this
aggregate metric. The leading solution passed all 1,060 public cases.
Its reported ratio is the reciprocal of the API field
\texttt{geometric\_mean\_speedup\_vs\_hw} ($1/0.23805$).
On this board the leading solution scored 4,362.8 on the public split
and 4,203.4 on the hidden split, a 3.7\% decrease relative to its public
score. The next two entries in the recorded 910C listing scored
4,037.1 and 4,030.1 on public cases and 4,149.1 and 4,132.8 on hidden
cases. The order among these three entries was preserved.
These results indicate high public-case correctness among
leading solutions alongside a substantial gap to the analytical bound.
They motivate the performance emphasis in \S\ref{sec:scoring}, without
establishing saturation across the entire benchmark.

\begin{table}[tbp]
\centering
\small
\caption{The frozen season-1 leaderboard (public API, 2026-11-11).
``Full pass'' counts solutions passing all 1{,}060 public cases;
``best dist.\ to \Thw'' is the best solution's geometric-mean ratio of
kernel time to the per-case hardware-limit time ($1\times$ would be at
the limit; larger is slower).}
\label{tab:field-results}
\begin{tabular}{@{}lrrrr@{}}
\toprule
Target & Solutions & Users & Full pass & Best dist.\ to \Thw \\
\midrule
910C  & 197 & 134 & 14 & $4.2\times$ \\
950PR & 128 &  63 &  3 & $3.6\times$ \\
950DT &  25 &  17 &  2 & $3.1\times$ \\
\bottomrule
\end{tabular}
\end{table}

\subsection{Downstream Agent Evaluation}
\label{sec:field-thirdparty}

Season 1 has been adopted as an evaluation substrate by research
groups outside the benchmark project. KOPE~\citep{chen2026beyond}, a self-evolving
kernel-optimization agent, takes the complete season-1 public suite
(``CANN Bench v0.4.0,'' Ascend 910C; 53 operators, 1,060 public cases)
as its task universe. Under GLM-5.2 it
passes 897/1,060 cases (84.6\%) against the CANNBot baseline's 613
(57.8\%), with a per-operator speedup geometric mean $1.54\times$
CANNBot's, while a GPU-tuned workflow (CUDA-Agent) transplanted to the
same suite passes only 14.7\% without solving one complete operator. These
results document downstream use of the suite to compare optimization
workflows on Ascend; the reported differences are specific to the tested
models, workflows, and platform.
    % 4 Season-1 Results and Adoption
% §5 Current Status and Future Work
\section{Current Status and Future Work}
\label{sec:roadmap}

\paragraph{Where season 2 stands.}
The scored mainline contains the task set and evaluation protocol described
in \S\ref{sec:dataset} and \S\ref{sec:evaluation}. Its theoretical anchors
have been re-derived and checked by an NPU-free workflow; re-measurement
on the final NPU case set remains outstanding (\S\ref{sec:thw} and
\S\ref{sec:baseline-policy}). A paired validation would run the same reference implementations and
agents on the frozen cases under a fixed budget, then report correctness
and $\Tcand/\Thw$ by device, tier and task cohort. The same timings would
support comparisons of both scoring functions, the operator cap and the
L5 score distribution. Cases faster than the anchor warrant inspection
of the modeled path and, on 950DT, sensitivity to the nominal bandwidth.
The experimental suites and extensions below
are separate from this released scoring scope.

\paragraph{The \texttt{bench\_lab} experimental track.}
Alongside the scored mainline, \texttt{bench\_lab/} holds fifteen
incubating suites outside the season-2 scoring manifest; promotion requires
a reviewed pull request. Two examples illustrate the proposed extensions.
\emph{(a)~NPU attention benchmark:} \texttt{npu\_benchmark\_bench}
curates 54 operators spanning the attention design space (core, sparse,
linear, vision), each with the standard artifacts and 20 cases, with
formerly internal random weights promoted to explicit inputs so goldens
are deterministic.
\emph{(b)~MC2 communication--computation fusion:} an Ascend-950-class
two-card suite of 15 subsets / 300 cases covering matmul and
grouped-GEMM fused with all-reduce, all-gather, all-to-all, and
reduce-scatter, in plain and quantized (INT8/FP8/MX~FP8) variants, with
a three-way CPU/device/candidate accuracy check and baselines measured
on 950DT/950PR. All cases are two-card by construction and do not
measure multi-card scalability; MC2 is the staging ground for a future
communication-fusion season --- a direction whose difficulty GPU-side
results already signal~\citep{ma2026commbench}.

\paragraph{Programming models and precision.}
Season 2 scores Ascend~C. The harness also includes PyPTO and
Triton-on-Ascend engines, while \texttt{bench\_lab} contains experimental
TileLang and PyPTO suites. These implementation paths are distinct from
the proposed PyPTO and TileLang leaderboards and the MC2 and quantized
inference extensions on the public platform roadmap
\citep{ascendcann2026launch}.

Current low-precision task coverage includes FP8 E4M3/E5M2 and packed FP4
E2M1/E1M2 outputs with E8M0 scales through the 950-only
\texttt{dynamic\_mx\_quant} task, and GGUF Q4\_0 weights through
\texttt{q4\_0\_dequant\_matmul} on all three scored targets
(Appendix~\ref{app:ops}). Proposed extensions include MXFP8 matmul paths
(already exercised in MC2) and broader packed-FP4 coverage. HiF4 tasks
remain speculative, motivated by public roadmap reporting for the
Ascend~960 generation. Season~2 contains no HiF8 tasks, and the precision
standard defines no HiF8 thresholds (Appendix~\ref{app:thresholds}).

\paragraph{Two expansion axes.}
The roadmap past season~2 runs along two axes. The first is \emph{more
devices}: the anchor pipeline is not tied to the three scored targets,
and extending hardware-anchored scoring to further Ascend parts and to
Kirin-class SoC NPUs would carry the same per-case discipline from the
data center to the device edge. The second is \emph{more kinds of
tasks}: beyond single-kernel generation, the same harness, anchoring,
and leaderboard machinery can host neighboring task families --- kernel
debugging and repair, model-deployment pipelines, and
reliability-oriented tasks that score robustness alongside speed. Both
axes follow the standing rule: new suites incubate in
\texttt{bench\_lab} and enter the scored mainline only through a season
rotation.
          % 5 Current Status and Future Work
% §6 Conclusion
\section{Conclusion}\label{sec:conclusion}

We introduced \textbf{CANN Bench 2}, the second season of the
Ascend-oriented kernel benchmark: 60 operators across five difficulty
tiers ($2/13/27/13/5$), with a new five-operator challenge tier tied to
named 2026 model lines; 20 public and 80 hidden cases per operator;
anchors re-derived for supported cases on the three target platforms
(Ascend 910C, 950PR, 950DT); performance-dominant scoring~v2, with the
per-case score in difference and log forms and a baseline-independent
breakthrough reward $\min(\Thw/\Tcand,\,3)$; anti-cheat V3 with a formal
submission contract; and seasonal rotation built on content-addressed
manifests and frozen, recomputable archives. Season~1's public run---600+
developers, 50+ teams, 18{,}000+ submissions between July and October
2026---supplied both the adoption evidence and the design lessons the new
season encodes.

The season-2 anchors are theoretical quantities checked by an NPU-free
workflow. NPU re-measurement on the final case set remains outstanding
(\S\ref{sec:thw}); the analytical bounds are distinct from measured
reference times.

Further work includes NPU revalidation of the anchors at
scale, on the final case set; kernel-DSL tracks (Triton, TileLang,
PyPTO); the MC2 multi-card communication--computation-fusion suite
already prototyped as an experimental track; the remaining precision
roadmap (MXFP8 and, speculatively, HiF4); and, further out,
broader device coverage and task families beyond kernel generation
(\S\ref{sec:roadmap}). The seasonal rotation
exists precisely so these changes can land without severing the record:
every archived season stays frozen and recomputable as the workloads,
precisions, and silicon it measures keep moving.
       % 6 Conclusion

\section*{Acknowledgments}
We thank Jiwei Yang, Hai Tao, and Jiong Jin for helpful discussions.
We also thank all community members who submitted entries to the CANN Bench
leaderboard, opened issues, or submitted pull requests.

\appendix
% Appendices
% ---------------------------------------------------------------------
\section{Per-Dtype Precision Thresholds}
\label{app:thresholds}

Season 2 carries the season-1 accuracy standard unchanged in structure:
relative error over all positions first, then dedicated absolute-error
regimes for small-value and catastrophic-cancellation positions
(\S\ref{sec:correctness}). Tables \ref{tab:thr-normal}--\ref{tab:thr-cancel} give the dtype thresholds.
For the first relative-error check we follow the implemented multiplier in
\texttt{utils/compare.py} at public revision \texttt{6b0bda1}. The worked
MARE row in the specification at that revision is inconsistent with the
multiplier in both its prose and the checker.

\begin{table}[ht]
\centering
\small
\caption{Normal-domain relative-error thresholds. The initial relative-error check passes when
$\mathrm{MERE} < \mathrm{Threshold}$ and
$\mathrm{MARE} < 10 \times \mathrm{Threshold}$, where
$\mathrm{MERE}/\mathrm{MARE}$ are the mean/max of
$|\mathit{actual}-\mathit{golden}|/(|\mathit{golden}|+10^{-7})$.}
\label{tab:thr-normal}
\begin{tabular}{@{}lcccccc@{}}
\toprule
 & FP16 & BF16 & FP32 & HiF32 & FP8 E4M3 & FP8 E5M2 \\
\midrule
Threshold (MERE)        & $2^{-10}$ & $2^{-7}$ & $2^{-13}$ & $2^{-11}$ & $2^{-3}$ & $2^{-2}$ \\
MARE bound & $10/1024$ & $10/128$ & $10/8192$ & $10/2048$ & $1.25$ & $2.5$ \\
\bottomrule
\end{tabular}
\end{table}

\begin{table}[ht]
\centering
\small
\caption{Small-value domain. Positions with
$|\mathit{golden}_{\mathrm{trunc}}| < \text{threshold}$ are judged by error
counts against the dtype-truncated golden; pass requires
$\mathrm{ErrorCount}_{\rm npu} / \max(\mathrm{ErrorCount}_{\rm cpu},1)
\le 2$.}
\label{tab:thr-small}
\begin{tabular}{@{}lcccccc@{}}
\toprule
 & FP16 & BF16 & FP32 & HiF32 & FP8 E4M3 & FP8 E5M2 \\
\midrule
Small-value threshold & $2^{-11}$ & $2^{-8}$  & $2^{-14}$ & $2^{-12}$ & $2^{-4}$ & $2^{-3}$ \\
Error bound           & $2^{-16}$ & $2^{-16}$ & $2^{-30}$ & $2^{-28}$ & $2^{-6}$ & $2^{-5}$ \\
\bottomrule
\end{tabular}
\end{table}

\begin{table}[ht]
\centering
\small
\caption{Catastrophic-cancellation regime. A position is a cancellation
candidate when $|\mathit{output}| < \text{cancel\_zero}$,
$|\mathit{golden}| < \text{cancel\_boundary}$, and the position is not in
the small-value domain; the same $\le 2$ error-count ratio applies. In the
current tables \texttt{cancel\_boundary} $=$ \texttt{cancel\_zero} for
every dtype.}
\label{tab:thr-cancel}
\begin{tabular}{@{}lcccccc@{}}
\toprule
 & FP16 & BF16 & FP32 & HiF32 & FP8 E4M3 & FP8 E5M2 \\
\midrule
cancel\_boundary $=$ cancel\_zero & $2^{-5}$ & $2^{-3}$ & $2^{-8}$ & $2^{-8}$ & $2^{-1}$ & $2^{0}$ \\
\bottomrule
\end{tabular}
\end{table}

\paragraph{Scope and activation notes.}
(i)~\emph{Integer dtypes} (int8/16/32/64, uint8, bool) require exact
equality (threshold $0$), float64 outputs use the FP32 rows, and an
unknown dtype string falls back to the FP32 thresholds.
(ii)~\emph{The FP8 rows are active}: the checker keys them to the PyTorch
dtype names \texttt{float8\_e4m3fn} and \texttt{float8\_e5m2}, and
season 2 exercises them through \texttt{dynamic\_mx\_quant}'s FP8
outputs.
(iii)~\emph{HiF32 rows are defined but dormant} --- no season-2 task
declares a HiF32 tensor --- and no HiF8 thresholds exist anywhere.
(iv)~\emph{FP4 and E8M0 have no threshold rows.} Logical FP4 outputs are
governed by the output-dtype contract gate, which accepts either packed
two-per-uint8 storage or the native packed dtypes
(\texttt{float4\_e2m1fn\_x2}/\texttt{float4\_e1m2fn\_x2}); at development revision \texttt{c3acf4ca}, packed \texttt{uint8} uses
integer equality, and a native packed candidate is viewed as
\texttt{uint8} before comparison. Both paths require matching shapes
and identical bytes.

% ---------------------------------------------------------------------
\section{The Season-2 Operator Suite}
\label{app:ops}

Tables \ref{tab:ops-l12}--\ref{tab:ops-l45} list all 60 season-2
operators. Every operator ships 20 public cases (ids 1--20) and 80 hidden
cases; the ``Cases'' column counts the public set. ``Platforms'': all $=$
910C/950PR/950DT; 950 $=$ 950PR/950DT only. Dtype lists are the
\texttt{proto.yaml} input/output declarations (abbreviated; i$n$ =
int$n$, u8 = uint8).

\begin{table}[ht]
\centering
\scriptsize
\caption{Season-2 operators, levels L1 (2 ops) and L2 (13 ops).}
\label{tab:ops-l12}
\begin{tabular}{@{}llclcc@{}}
\toprule
Operator & Category & Cases & Dtypes & Platforms & New \\
\midrule
\multicolumn{6}{@{}l}{\emph{Level 1 --- basic}} \\
\texttt{exp}     & Elementwise & 20 & fp16, bf16, fp32 & all & \\
\texttt{swi\_glu} & Elementwise & 20 & fp16, bf16, fp32 & all & \\
\midrule
\multicolumn{6}{@{}l}{\emph{Level 2 --- intermediate}} \\
\texttt{apply\_rotary\_pos\_emb} & FusedComposite & 20 & fp16, bf16, fp32 & all & \\
\texttt{arg\_max}            & SortSelect      & 20 & fp16, bf16, fp32, i32, i64 & all & \\
\texttt{cross\_entropy\_loss} & NumericalStable & 20 & fp16, bf16, fp32, i32, i64 & all & \\
\texttt{cummin}              & Reduction       & 20 & fp16, bf16, fp32, i32, i64 & all & \\
\texttt{dynamic\_quant}      & FusedComposite  & 20 & fp16, bf16, fp32, i8 & all & \\
\texttt{gather}              & IndexGather     & 20 & fp16, bf16, fp32, i8, i32, i64 & all & \\
\texttt{gcd}                 & Broadcast       & 20 & i16, i32, i64 & all & \\
\texttt{grid\_sampler\_3d}   & FusedComposite  & 20 & fp16, fp32 & all & \\
\texttt{image\_resize\_normalize} & FusedComposite & 20 & fp16, bf16, fp32 & all & $\checkmark$ \\
\texttt{rms\_norm}           & Normalization   & 20 & fp16, bf16, fp32 & all & \\
\texttt{scatter}             & ScatterUpdate   & 20 & fp16, bf16, fp32, i32, i64 & all & \\
\texttt{softmax}             & Normalization   & 20 & fp16, bf16, fp32 & all & \\
\texttt{unsorted\_segment\_sum} & ScatterUpdate & 20 & fp16, bf16, fp32, i32, i64 & all & \\
\bottomrule
\end{tabular}
\end{table}

\begin{table}[ht]
\centering
\scriptsize
\caption{Season-2 operators, level L3 (27 ops, advanced).}
\label{tab:ops-l3}
\begin{tabular}{@{}llclcc@{}}
\toprule
Operator & Category & Cases & Dtypes & Platforms & New \\
\midrule
\texttt{add\_rms\_norm\_dynamic\_quant} & FusedComposite & 20 & fp16, bf16, fp32, i8 & all & \\
\texttt{aggregate\_hidden}        & Convolution & 20 & fp16, bf16, bool & all & $\checkmark$ \\
\texttt{aggregate\_hidden\_grad}  & Convolution & 20 & fp16, bf16, bool & all & $\checkmark$ \\
\texttt{categorical\_embedding\_bag} & Index    & 20 & fp16, bf16, fp32, i32, i64 & all & $\checkmark$ \\
\texttt{conv\_2d}                 & Contraction & 20 & fp16, bf16, fp32 & all & \\
\texttt{conv\_3d\_backprop\_filter} & Contraction & 20 & fp16, bf16 & all & \\
\texttt{depthwise\_conv\_2d}      & Contraction & 20 & fp16, bf16, fp32 & all & \\
\texttt{dequant\_swiglu\_quant}   & FusedComposite & 20 & fp16, bf16, fp32, i8, i32 & all & \\
\texttt{dilation\_2d}             & Contraction & 20 & fp16 & all & \\
\texttt{embedding\_hash\_table\_}\allowbreak\texttt{lookup\_or\_insert} & HashTable & 20 & fp32, i32, i64 & 950 & $\checkmark$ \\
\texttt{engram\_gate\_fusion}     & VVFusion    & 20 & bf16, fp32 & all & \\
\texttt{grouped\_matmul}          & Contraction & 20 & fp16, bf16, fp32 & all & \\
\texttt{kv\_cache\_append}        & Transform   & 20 & fp16, bf16, fp32, i32, i64 & all & $\checkmark$ \\
\texttt{mhc\_post\_grad}          & Attention   & 20 & fp16, bf16, fp32 & all & $\checkmark$ \\
\texttt{mhc\_sinkhorn}            & VVFusion    & 20 & fp32 & all & \\
\texttt{moe\_gating\_top\_k\_softmax} & LayoutTransform & 20 & fp16, bf16, fp32, i32, bool & all & \\
\texttt{moe\_re\_routing}         & LayoutTransform & 20 & fp16, bf16, fp32, i8, i32, i64 & all & \\
\texttt{nms}                      & SortSelect  & 20 & fp32, i64 & all & \\
\texttt{q4\_0\_dequant\_matmul}   & Contraction & 20 & fp16, bf16, fp32 (+Q4\_0 u8 wts) & all & $\checkmark$ \\
\texttt{quant\_matmul}            & Contraction & 20 & fp16, bf16, fp32, i8, i32 & all & \\
\texttt{roi\_align}               & FusedComposite & 20 & fp16, fp32 & all & \\
\texttt{scatter\_block\_update}   & IndexGather & 20 & fp16, bf16, fp32, i8, i32, i64 & all & $\checkmark$ \\
\texttt{strided\_slice}           & LayoutTransform & 20 & fp16, bf16, fp32, i8, i32, i64, u8 & all & \\
\texttt{top\_k}                   & SortSelect  & 20 & fp16, bf16, fp32, i8, i32, i64, u8 & all & \\
\texttt{transpose}                & LayoutTransform & 20 & fp16, bf16, fp32, i8, i16, i32, i64 & all & \\
\texttt{unique}                   & SortSelect  & 20 & fp16, bf16, fp32, i8, i32, i64, u8 & all & \\
\texttt{weight\_quant\_batch\_matmul} & Contraction & 20 & fp16, bf16, fp32, i8 & all & \\
\bottomrule
\end{tabular}
\end{table}

\begin{table}[ht]
\centering
\scriptsize
\caption{Season-2 operators, levels L4 (13 ops, complex) and L5 (5 ops,
frontier). All five L5 operators are new fused-composite cores tied to
named 2026 model families (\S\ref{sec:l5}).}
\label{tab:ops-l45}
\begin{tabular}{@{}llclcc@{}}
\toprule
Operator & Category & Cases & Dtypes & Platforms & New \\
\midrule
\multicolumn{6}{@{}l}{\emph{Level 4 --- complex}} \\
\texttt{attention\_residual}      & FusedComposite & 20 & fp16, bf16 & all & $\checkmark$ \\
\texttt{dynamic\_mx\_quant}       & Quantization & 20 & fp16, bf16 $\to$ fp8/fp4 + e8m0 & 950 & $\checkmark$ \\
\texttt{fft\_conv}                & FusedComposite & 20 & fp32 & all & $\checkmark$ \\
\texttt{flash\_attention\_score\_}\allowbreak\texttt{grad\_enhance} & FusedComposite & 20 & fp16, bf16, fp32, u8, bool & all & $\checkmark$ \\
\texttt{fused\_causal\_conv1d}    & Convolution  & 20 & fp16, bf16, i32 & all & $\checkmark$ \\
\texttt{gqa}                      & FusedComposite & 20 & fp16, bf16 & all & \\
\texttt{grouped\_matmul\_swiglu\_quant} & FusedComposite & 20 & fp32, i8 & all & \\
\texttt{linear\_cross\_entropy}   & FusedComposite & 20 & fp16, bf16, fp32, i32 & all & $\checkmark$ \\
\texttt{lstm}                     & FusedComposite & 20 & fp16, bf16, fp32 & all & \\
\texttt{mla}                      & FusedComposite & 20 & fp16, bf16 & all & \\
\texttt{mla\_prolog}              & FusedComposite & 20 & bf16 & all & \\
\texttt{selective\_scan}          & FusedComposite & 20 & fp16, bf16, fp32 & all & $\checkmark$ \\
\texttt{sparse\_flash\_attention} & FusedComposite & 20 & fp16, bf16, i32 & all & \\
\midrule
\multicolumn{6}{@{}l}{\emph{Level 5 --- frontier}} \\
\texttt{compressed\_sparse\_attention\_core} & FusedComposite & 20 & fp16, bf16, fp32, i32 & all & $\checkmark$ \\
\texttt{kimi\_delta\_attention}   & FusedComposite & 20 & fp16, bf16, fp32 & all & $\checkmark$ \\
\texttt{lact\_ttt\_chunk}         & FusedComposite & 20 & fp16, bf16, fp32 & all & $\checkmark$ \\
\begin{tabular}[t]{@{}l@{}}\texttt{sparse\_lightning\_indexer\_}\\
\texttt{\ \ grad\_kl\_loss\_enhance}\end{tabular}
                                  & FusedComposite & 20 & fp16, bf16, fp32, i32 & all & $\checkmark$ \\
\texttt{tensor\_program\_vm}      & FusedComposite & 20 & fp16, bf16, fp32, i32 & all & $\checkmark$ \\
\bottomrule
\end{tabular}
\end{table}

\clearpage
\bibliographystyle{unsrtnat}
\begingroup\small
\bibliography{refs}

@misc{ascendcann2026launch,
  author       = {{Ascend CANN (official account)}},
  title        = {{AI} operator development enters the quantifiable era: the
                  {CANN-Bench} public evaluation platform launches on {July}~17},
  howpublished = {CSDN Agent-Developer Community},
  year         = {2026},
  url          = {https://adg.csdn.net/6a58be2410ee7a33f28e2ccc.html},
  note         = {In Chinese. Published 2026-07-16; documents the 2026-07-17 launch of
                  cannbench.com, the L1--L4 public leaderboard, and the
                  PyPTO/TileLang/MC2/quantized-inference roadmap.
                  Accessed 2026-11-11}
}

@misc{atomgit2026season,
  author       = {{AtomGit Open-Source Community}},
  title        = {{CANNBench Season 1} offline technical salon opens in
                  {Nanjing}},
  howpublished = {AtomGit community announcement (CSDN)},
  year         = {2026},
  url          = {https://gitcode.csdn.net/6acc7d9549ed150a32d70daf.html},
  note         = {In Chinese. Published 2026-10-12; reports 600+ developers,
                  50+ teams, and 18{,}000+ cumulative submissions since the
                  May repository release and July platform launch, and
                  announces plans for the 2026-10-17 Nanjing salon.
                  Accessed 2026-11-11}
}

@misc{chen2026beyond,
  author = {Chen, Siyuan and Hou, Runlin and Wu, Shenxiu and Sun, Yansong and
            Cao, Junming and Zhang, Yiyu and Shao, Shudi and Qiu, Junhao and
            Lu, Zhichao and Zhang, Qingfu},
  title  = {Beyond Scaling: Self-Evolving {LLM} Agents for Hardware Kernel
            Optimization via an Experience-Driven Workflow and Experience
            Graph Memory},
  year   = {2026},
  note   = {arXiv:2608.25570. Evaluates on CANN Bench v0.4.0 (53 operators,
            1,060 public cases) on Ascend 910C, with CANNBot as baseline
            through the same evaluator}
}

@article{deepseek2025v32,
  author  = {{DeepSeek-AI}},
  title   = {{DeepSeek-V3.2}: Pushing the Frontier of Open Large Language
             Models},
  journal = {arXiv preprint arXiv:2512.02556},
  year    = {2025}
}

@article{deepseek2026engram,
  author  = {Cheng, Xin and Tian, Rui and Zeng, Wangding and Dai, Damai and
             Chen, Qinyu and others},
  title   = {Conditional Memory via Scalable Lookup: A New Axis of Sparsity
             for Large Language Models},
  journal = {arXiv preprint arXiv:2601.07372},
  year    = {2026}
}

@article{deepseek2026v4,
  author  = {{DeepSeek-AI}},
  title   = {{DeepSeek-V4}: Towards Highly Efficient Million-Token Context
             Intelligence},
  journal = {arXiv preprint arXiv:2606.19348},
  year    = {2026}
}

@article{du2026measuring,
  author  = {Du, Mingzhe and Luu, Anh Tuan and Huang, Dong and Ng, See-Kiong},
  title   = {Measuring the Checker: Mutation Analysis for {GPU}-Kernel
             Benchmark Oracles},
  journal = {arXiv preprint arXiv:2609.22220},
  year    = {2026}
}

@article{gao2026cann,
  author  = {Gao, Xue-Jian and Pan, Deng and Su, Yueming and Li, Jiasheng and
             Du, Bin and Zhu, Fengming and Ma, Chengdi and Fan, Junyi and
             Liao, Qichen and Hu, Chengqiu and Chen, Xinxian and Zheng,
             Lingchao and Li, Jun and Yang, Jiwei and Fan, Yuwei},
  title   = {{CANN Bench}: Benchmarking Agent Generated Kernels against Real
             {NPU} and Algorithmic Limits},
  journal = {arXiv preprint arXiv:2607.20518},
  year    = {2026}
}

@misc{gerganov2023gguf,
  author       = {Gerganov, Georgi and {llama.cpp contributors}},
  title        = {{GGUF} File Format Specification},
  year         = {2023},
  howpublished = {ggml project documentation,
                  \url{https://github.com/ggml-org/ggml/blob/master/docs/gguf.md}}
}

@inproceedings{zhang2025kernelbot,
  author    = {Zhang, Alex L. and Sirovatka, Matej and Schultheis, Erik and
               Horowitz, Benjamin and Saroufim, Mark},
  title     = {{KernelBot}: A Competition Platform for Writing Heterogeneous
               {GPU} Code},
  booktitle = {Championing Open-source Development in ML (CODEML) Workshop
               at ICML},
  year      = {2025},
  note      = {\url{https://openreview.net/forum?id=bq9U4dmuyJ}}
}

@article{gu2023mamba,
  author  = {Gu, Albert and Dao, Tri},
  title   = {Mamba: Linear-Time Sequence Modeling with Selective State
             Spaces},
  journal = {arXiv preprint arXiv:2312.00752},
  year    = {2023}
}

@inproceedings{gupta2012persistent,
  author       = {Gupta, Kshitij and Stuart, Jeff A. and Owens, John D.},
  title        = {A Study of Persistent Threads Style {GPU} Programming for {GPGPU} Workloads},
  booktitle    = {Innovative Parallel Computing (InPar)},
  year         = {2012},
}

@misc{hazy2025megakernel,
  author       = {Spector, Benjamin and Juravsky, Jordan and Sul, Stuart and
                  Dugan, Owen and Lim, Dylan and Fu, Dan and Arora, Simran
                  and R{\'e}, Christopher},
  title        = {Look Ma, No Bubbles! {D}esigning a Low-Latency Megakernel
                  for {Llama-1B}},
  year         = {2025},
  howpublished = {Hazy Research blog, May 27, 2025,
                  \url{https://hazyresearch.stanford.edu/blog/2025-05-27-no-bubbles}}
}

@article{hsu2024liger,
  author  = {Hsu, Pin-Lun and Dai, Yun and Kothapalli, Vignesh and
             Song, Qingquan and Tang, Shao and others},
  title   = {Liger Kernel: Efficient {Triton} Kernels for {LLM} Training},
  journal = {arXiv preprint arXiv:2410.10989},
  year    = {2024}
}

@inproceedings{huang2026realistictritonbench,
  author    = {Huang, Jinjun and Wen, Zhongzhen and Xu, Tongtong and
               Yan, Meng and Xia, Xin and Liu, Zhongxin},
  title     = {{RealisticTritonBench}: A Benchmark for {Triton}-Kernel
               Generation in Real-World {AI} Frameworks},
  booktitle = {Proceedings of the IEEE/ACM International Conference on
               Automated Software Engineering (ASE)},
  year      = {2026},
  note      = {arXiv:2608.12004}
}

@inproceedings{jain2024livecodebench,
  author    = {Jain, Naman and Han, King and Gu, Alex and Li, Wen-Ding and
               Yan, Fanjia and Zhang, Tianjun and Wang, Sida and
               Solar-Lezama, Armando and Sen, Koushik and Stoica, Ion},
  title     = {{LiveCodeBench}: Holistic and Contamination Free Evaluation
               of Large Language Models for Code},
  booktitle = {International Conference on Learning Representations (ICLR)},
  year      = {2025},
  note      = {arXiv:2403.07974}
}

@misc{jordan2024muon,
  author       = {Jordan, Keller and Jin, Yuchen and Boza, Vlado and
                  You, Jiacheng and Cesista, Franz and Newhouse, Laker and
                  Bernstein, Jeremy},
  title        = {Muon: An Optimizer for Hidden Layers in Neural Networks},
  year         = {2024},
  howpublished = {Blog post,
                  \url{https://kellerjordan.github.io/posts/muon/}}
}

@article{kimi2025linear,
  author  = {{Kimi Team}},
  title   = {Kimi Linear: An Expressive, Efficient Attention Architecture},
  journal = {arXiv preprint arXiv:2510.26692},
  year    = {2025}
}

@article{kimi2026attnres,
  author  = {{Kimi Team}},
  title   = {Attention Residuals},
  journal = {arXiv preprint arXiv:2603.15031},
  year    = {2026}
}

@article{lange2025towards,
  author  = {Lange, Robert Tjarko and Sun, Qi and Prasad, Aaditya and
             Faldor, Maxence and Tang, Yujin and Ha, David},
  title   = {Towards Robust Agentic {CUDA} Kernel Benchmarking, Verification,
             and Optimization},
  journal = {arXiv preprint arXiv:2509.14279},
  year    = {2025}
}

@article{lin2026solexecbench,
  author  = {Lin, Edward and Modi, Sahil and Hari, Siva Kumar Sastry and
             Huang, Qijing and others},
  title   = {{SOL-ExecBench}: Speed-of-Light Benchmarking for Real-World
             {GPU} Kernels against Hardware Limits},
  journal = {arXiv preprint arXiv:2603.19173},
  year    = {2026}
}

@misc{ma2026commbench,
  author = {Ma, Shuang and others},
  title  = {{CommBench}: Can {LLMs} Write Correct and Efficient {GPU} Communication Code?},
  year   = {2026},
  note   = {arXiv:2608.04450. 100+ GPU communication-kernel tasks (P2P,
            collectives, compute--communication fusion); best model correct
            and competitive on only 30.7\%}
}

@article{meta2026kernelbench,
  author  = {Zhang, Yunxiang and Yu, Ping and Wang, Jianyu and others},
  title   = {{KernelBench-Verified}: Do {LLM}-Generated Kernels Actually
             Beat {PyTorch}?},
  journal = {arXiv preprint arXiv:2607.16241},
  year    = {2026}
}

@inproceedings{cheng2026mpk,
  author    = {Cheng, Xinhao and Zhang, Zhihao and Zhou, Yu and others},
  title     = {{MPK}: A Compiler and Runtime for Mega-Kernelizing Tensor
               Programs},
  booktitle = {Proceedings of the 20th USENIX Symposium on Operating
               Systems Design and Implementation (OSDI)},
  year      = {2026},
  note      = {arXiv:2512.22219}
}

@techreport{ocp2023mx,
  author       = {{Open Compute Project}},
  title        = {{OCP} Microscaling Formats ({MX}) Specification, Version 1.0},
  institution  = {Open Compute Project Foundation},
  year         = {2023},
}

@article{ouyang2025kernelbench,
  author  = {Ouyang, Anne and Guo, Simon and Arora, Simran and
             Zhang, Alex L. and Hu, William and R{\'e}, Christopher and
             Mirhoseini, Azalia},
  title   = {{KernelBench}: Can {LLMs} Write Efficient {GPU} Kernels?},
  journal = {arXiv preprint arXiv:2502.10517},
  year    = {2025}
}

@inproceedings{poli2023hyena,
  author       = {Poli, Michael and Massaroli, Stefano and Nguyen, Eric and Fu, Daniel Y. and Dao, Tri and Baccus, Stephen and Bengio, Yoshua and Ermon, Stefano and R{\'e}, Christopher},
  title        = {Hyena Hierarchy: Towards Larger Convolutional Language Models},
  booktitle    = {International Conference on Machine Learning (ICML)},
  year         = {2023},
  eprint       = {2302.10866},
  archivePrefix= {arXiv},
}

@article{snowflake2026fastkernels,
  author  = {Oliaro, Gabriele and Lee, Jaeseong and Fu, Yichao and others},
  title   = {{FastKernels}: Benchmarking {GPU} Kernel Generation in
             Production},
  journal = {arXiv preprint arXiv:2605.23215},
  year    = {2026}
}

@article{sun2024ttt,
  author  = {Sun, Yu and Li, Xinhao and Dalal, Karan and Xu, Jiarui and
             Vikram, Arjun and others},
  title   = {Learning to (Learn at Test Time): {RNNs} with Expressive
             Hidden States},
  journal = {arXiv preprint arXiv:2407.04620},
  year    = {2024}
}

@article{tschand2026jaxbench,
  author  = {Tschand, Arya and Hong, Charles and Walker, Julian and others},
  title   = {{JAXBench}: Benchmarking Autonomous {TPU} Kernel Optimization},
  journal = {arXiv preprint arXiv:2607.20466},
  year    = {2026}
}

@inproceedings{white2024livebench,
  author    = {White, Colin and Dooley, Samuel and Roberts, Manley and
               Pal, Arka and Feuer, Ben and Jain, Siddhartha and
               Shwartz-Ziv, Ravid and Jain, Neel and Saifullah, Khalid and
               others},
  title     = {{LiveBench}: A Challenging, Contamination-Limited {LLM}
               Benchmark},
  booktitle = {International Conference on Learning Representations (ICLR)},
  year      = {2025},
  note      = {arXiv:2406.19314}
}

@article{xie2025mhc,
  author  = {Xie, Zhenda and Wei, Yixuan and Cao, Huanqi and
             Zhao, Chenggang and others},
  title   = {{mHC}: Manifold-Constrained Hyper-Connections},
  journal = {arXiv preprint arXiv:2512.24880},
  year    = {2025}
}

@inproceedings{xing2026flashinferbench,
  author    = {Xing, Shanli and Zhai, Yiyan and Jiang, Alexander and others},
  title     = {{FlashInfer-Bench}: Building the Virtuous Cycle for
               {AI}-driven {LLM} Systems},
  booktitle = {Proceedings of Machine Learning and Systems (MLSys)},
  year      = {2026},
  note      = {arXiv:2601.00227}
}

@article{yang2026are,
  author  = {Yang, Lingyun and others},
  title   = {Are {LLM}-Generated {GPU} Kernels Production-Ready? {A}
             Trace-Driven Benchmark and Optimization Agent},
  journal = {arXiv preprint arXiv:2607.14541},
  year    = {2026}
}

@inproceedings{zhang2025ttt,
  author       = {Zhang, Tianyuan and others},
  title        = {Test-Time Training Done Right},
  booktitle    = {International Conference on Learning Representations (ICLR)},
  year         = {2026},
  eprint       = {2505.23884},
  archivePrefix= {arXiv},
}
\endgroup

\end{document}